\documentclass{IEEEtran}
\usepackage{cite}
\usepackage{amsmath,amssymb,amsfonts}
\usepackage{algorithmic}
\usepackage{graphicx}
\usepackage{url}
\usepackage{textcomp}
\usepackage{tikz}
\usetikzlibrary{arrows.meta,calc}
\usepackage[hidelinks]{hyperref}
\newcommand{\matZ}{\boldsymbol{\mathsf{Z}}}
\def\BibTeX{{\rm B\kern-.05em{\sc i\kern-.025em b}\kern-.08em
    T\kern-.1667em\lower.7ex\hbox{E}\kern-.125emX}}
\begin{document}
\title{SIE-GSTC Formulation for Closed Bianisotropic Metasurfaces with Passive Lossless Synthesis}
\author{German Farinas Perez, \IEEEmembership{Graduate Student Member, IEEE},
and Jordan Budhu, \IEEEmembership{Senior Member, IEEE}
\thanks{This work has been submitted to the IEEE for possible publication. Copyright may be transferred without notice, after which this version may no longer be accessible.}
\thanks{G. Farinas Perez and J. Budhu are with the Bradley Department of Electrical and Computer Engineering, Virginia Tech, Blacksburg, VA 24061 USA (e-mail: germanf@vt.edu; jbudhu@vt.edu).}
}

\maketitle

\begin{abstract}
Modeling closed bianisotropic metasurfaces using surface integral
equations (SIEs) requires coupling the interior and exterior fields
through the electric, magnetic, and magnetoelectric surface tensors.
We present an SIE formulation incorporating generalized
sheet transition conditions (GSTCs) with normal surface polarizations
omitted. The GSTCs express
the boundary fields in terms of equivalent currents, and these
relations are substituted into the interior and exterior SIEs.
This preserves standard SIE operator assembly and confines the
surface-parameter dependence to local coupling terms. The same
GSTCs are recast as a least-squares problem for reciprocal surface
parameters, with emphasis on passive lossless synthesis. These
designs require local conservation of normal power. One or several
prescribed transformations are fitted using a common tensor set.
Spherical and circular-arc spindle examples demonstrate dipole
impedance matching and polarization conversion for uniform and
spatially varying sheets, with simulated fields agreeing with
prescribed targets and independent reference solutions. In the
polarization-conversion example, adding a complementary
transformation uniquely determines the surface parameters within
the reciprocal lossless model.
\end{abstract}


\section{Introduction}
\label{sec:introduction}

Metasurfaces consist of subwavelength magnetoelectric polarizable
particles arranged to transform the fields on one side into prescribed
fields on the opposing side~\cite{BudhuGrbic+2021+4075+4112}, enabling
manipulation of wave amplitude, phase, and polarization. When placed
along a closed boundary, a metasurface can control both externally
scattered fields and radiation from enclosed sources. Predicting these
effects requires models that account for both the surface geometry and
the electromagnetic response of the sheet.

For design and analysis, the collective response of the subwavelength elements can be represented by an infinitesimally thin sheet characterized by homogenized surface parameters. These parameters may vary along the surface and enter the generalized sheet transition conditions (GSTCs), which relate the electromagnetic fields on its two sides.

This surface description makes surface integral equations (SIEs) a natural choice for numerical analysis. For piecewise homogeneous media, SIE formulations express the fields in terms of equivalent electric and magnetic currents on the interfaces, requiring only a surface mesh. These currents are directly related to the tangential fields appearing in the GSTCs, providing a way to incorporate the metasurface response into the coupled interior and exterior field problems.

The distinctive feature of a bianisotropic metasurface is the presence
of nonzero magnetoelectric coupling tensors. This coupling allows
electric fields to induce magnetic surface currents and magnetic
fields to induce electric surface currents. Chiral and pseudochiral
responses are relevant to polarization manipulation, while omega
coupling supports impedance matching and asymmetric reflection~\cite{PfeifferGrbic2014optimal,photonics8060197}.
For example, polarization rotation independent of the incident linear
polarization requires chirality for a reciprocal, electrically thin
metasurface at normal incidence~\cite{asadchy2018bianisotropic}.
For tangential reciprocal sheets, the magnetoelectric terms increase
the number of independent surface parameters from six to ten.
The additional parameters provide more degrees of freedom when synthesizing a
single sheet for multiple prescribed transformations~\cite{budhu2024aperiodic}.

Physically, these bianisotropic responses can be realized using
unit cells of cascaded metallic claddings separated by dielectric
spacers. This approach has been used for polarization-control
devices~\cite{PfeifferGrbic2014optimal}, and reciprocal lossless designs
commonly employ three or four layers~\cite{photonics8060197}. Modeling these responses on a closed
curved surface requires retaining the complete tangential tensors,
accounting for their local orientation, and coupling the interior
and exterior fields through the GSTCs.

Previous reports have incorporated GSTCs into integral-equation
solvers for two-dimensional domains and three-dimensional surfaces
with restricted constitutive responses. Smy et al.~\cite{Smy2022ie_gstc}
developed a two-dimensional solver that includes the complete
susceptibility tensors, including normal polarizations and their
surface derivatives. For three-dimensional nonpenetrating
metasurfaces, Kim et al.~\cite{kim2025three} developed an
integral-equation formulation for composite metallic and metasurface
structures. Their model assumes zero interior fields, so it does not
require coupling interior and exterior SIEs. It uses scalar tangential
electric and magnetic susceptibilities and excludes magnetoelectric
coupling.

For penetrable three-dimensional metasurfaces, Celis Sierra
et al.~\cite{sierra2026sie} coupled the interior and exterior SIEs
through monoanisotropic GSTCs. Their formulation neglects the normal
surface polarizations and excludes magnetoelectric coupling, while
retaining anisotropic electric and magnetic responses. They also
report dense-mesh breakdown under mesh refinement, which increases
the number of iterations required for convergence. Although they
suggest extending advanced SIE preconditioning techniques to the
coupled SIE-GSTC system, this extension is not developed in their
study. Budhu and
Dault~\cite{budhu2026sie} introduced an SIE-GSTC formulation for
reciprocal omega-type bi-isotropic impedance sheets covering
arbitrarily shaped dielectric objects. Their model includes
magnetoelectric coupling while retaining isotropic electric and
magnetic surface responses.

More recent preprints include a single-trace SIE-GSTC solver for open bianisotropic sheets in a common background medium~\cite{sierra2026singletrace}. A second approach starts from
bianisotropic volume integral equations (VIEs), reduces them to
surface integrals through a thin-sheet approximation, and retains
tangential and normal flux densities as
unknowns~\cite{sierra2026thinsheet}.

The monoanisotropic formulation in~\cite{sierra2026sie} incorporates
the GSTCs through linear combinations with the interior and exterior
SIEs. Here, we formulate the coupled problem for closed bianisotropic
metasurfaces by expressing the tangential total fields in terms
of the equivalent currents and the surface parameters of the GSTCs and substituting these
relations into the SIEs. This construction retains the classical
$\mathcal L$ and $\mathcal K$ operators, with the surface parameter
dependence confined to local GSTC coupling terms.
A preliminary version of this GSTC enforcement approach was presented
in~\cite{farinas2026_sie-gstc}, with numerical validation limited to a
uniform bi-isotropic spherical metasurface.

Conventional GSTC synthesis typically solves a square linear system by
matching the numbers of equations and unknowns through a fixed number of
stipulated field transformations, each contributing four scalar equations
per surface point. For general bianisotropic tangential tensors with 16
unknowns, four independent transformations are required to form a
determined system~\cite{jia2019synthesis,achouri2021electromagnetic},
whereas monoanisotropic sheets with 8 unknowns require two
transformations~\cite{sierra2026sie}. In contrast, we recast the GSTCs
as a general least-squares problem, removing the requirement that the
number of equations match the number of unknowns. This formulation fits
one or several prescribed field transformations using a common set of
surface tensors, and accommodates both general complex tensors and
constrained reciprocal passive lossless designs.

Numerical examples demonstrate dipole impedance matching with an
omega-type sheet and polarization conversion with general
bianisotropic tensors. The progression from one to two prescribed
transformations shows how additional field requirements can resolve
the nonuniqueness of the synthesized parameters.

Matrix assembly is implemented in CUDA, and the resulting dense
system is solved on a graphics processing unit (GPU) using
cuSOLVER LU factorization.
Source code and example configurations are provided at
\url{https://github.com/sie-mom/sie-gstc-2026}~\cite{farinas2026siegstccode},
with implementation documentation at
\url{https://sie-mom.github.io/sie-gstc-2026/}, to support
reproduction of the numerical results.

Section~\ref{sec:integral_equation_system} derives the coupled
SIE-GSTC system. Section~\ref{sec:mom_discretization} presents its
Rao--Wilton--Glisson (RWG) discretization and the assembly of the
local GSTC coupling matrix.
Section~\ref{sec:surface_parameter_synthesis} develops the
reciprocal synthesis procedure and its lossless and omega-type
specializations. Section~\ref{sec:numerical_validation} validates
the formulation and synthesis using the dipole examples, and
Section~\ref{sec:conclusion} summarizes the main findings.
Appendix~\ref{app:fem_formulation} describes the finite-element validation models
used in the comparisons.

\section{Integral Equation System}
\label{sec:integral_equation_system}

This section develops a general method for incorporating GSTCs into the
interior and exterior SIEs of a closed bianisotropic metasurface.
We first use the GSTCs to express the tangential total fields on each side in
terms of the equivalent surface current densities and the constitutive surface material parameter tensors. Substituting these relations into the
SIEs yields a coupled system for the four equivalent surface currents.

\subsection{Geometry and Surface Integral Operators}

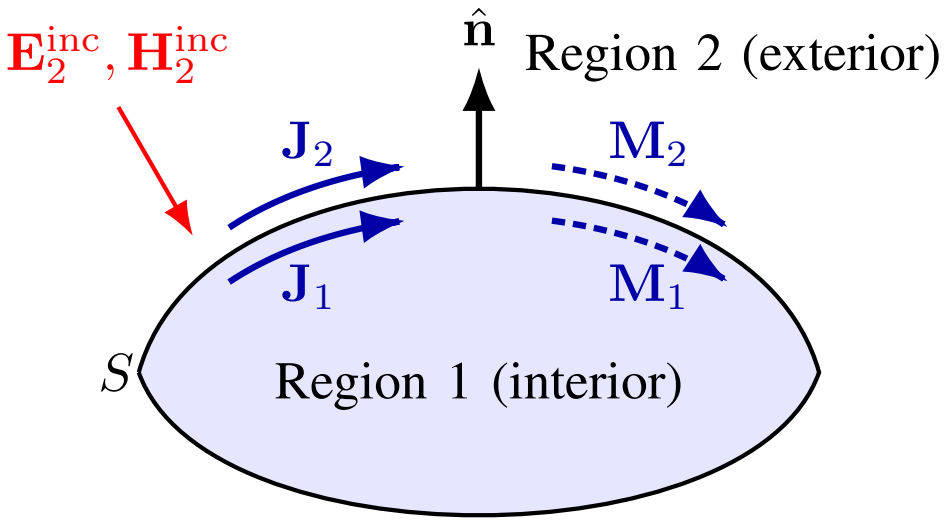
\begin{figure}[t]
  \centering
  \begin{tikzpicture}[scale=0.9, >=Latex,
    current/.style={very thick, ->, blue!65!black},
    electric current/.style={current, solid},
    magnetic current/.style={current, dash pattern=on 2.5pt off 1.5pt}]
    \fill[blue!10] (-2.5,-0.6) .. controls (-2.0,1.2) and (2.0,1.2) .. (2.5,-0.6)
                              .. controls (2.0,-2.0) and (-2.0,-2.0) .. (-2.5,-0.6);
    \draw[thick] (-2.5,-0.6) .. controls (-2.0,1.2) and (2.0,1.2) .. (2.5,-0.6) .. controls (2.0,-2.0) and (-2.0,-2.0) .. (-2.5,-0.6) node[left, xshift=1mm] {$S$};
    \node[above right] at (0.2, 1.4) {Region 2 (exterior)};
    \node at (0, -0.7) {Region 1 (interior)};
    \draw[very thick, ->] (0, 0.75) -- (0, 1.65) node[above] {$\hat{\mathbf{n}}$};
    \draw[electric current] plot[domain=0.20:0.42, samples=30, variable=\t]
      ({-2.5+1.5*\t+10.5*\t*\t-7*\t*\t*\t},
       {-0.6+5.4*\t-5.4*\t*\t+0.20});
    \draw[magnetic current] plot[domain=0.58:0.80, samples=30, variable=\t]
      ({-2.5+1.5*\t+10.5*\t*\t-7*\t*\t*\t},
       {-0.6+5.4*\t-5.4*\t*\t+0.20});
    \draw[electric current] plot[domain=0.20:0.42, samples=30, variable=\t]
      ({-2.5+1.5*\t+10.5*\t*\t-7*\t*\t*\t},
       {-0.6+5.4*\t-5.4*\t*\t-0.20});
    \draw[magnetic current] plot[domain=0.58:0.80, samples=30, variable=\t]
      ({-2.5+1.5*\t+10.5*\t*\t-7*\t*\t*\t},
       {-0.6+5.4*\t-5.4*\t*\t-0.20});
    \node[blue!65!black] at (-1.25, 1.08) {$\mathbf{J}_2$};
    \node[blue!65!black] at (1.25, 1.08) {$\mathbf{M}_2$};
    \node[blue!65!black] at (-1.25, 0.03) {$\mathbf{J}_1$};
    \node[blue!65!black] at (1.25, 0.03) {$\mathbf{M}_1$};
    \draw[->, thick, red] (-2.65, 1.35) -- (-2.10, 0.40);
    \node[red, above=1pt] at (-2.65, 1.35)
      {$\mathbf{E}_2^{\mathrm{inc}}, \mathbf{H}_2^{\mathrm{inc}}$};
  \end{tikzpicture}
  \caption{Closed interface $S$ separating the interior (region~1) and exterior (region~2), with the unit normal directed toward region~2. Solid and dashed curved arrows schematically indicate the tangential equivalent electric ($\mathbf J_i$) and magnetic ($\mathbf M_i$) currents, respectively, on each side of $S$. Exterior excitation is illustrated; the formulation allows sources in either or both regions.}
  \label{fig:geometry}
\end{figure}

We consider time-harmonic fields with the $e^{+j\omega t}$ convention.
A closed, orientable metasurface $S$ separates the homogeneous interior
region~1, with parameters $(\varepsilon_1,\mu_1,k_1)$, from the
homogeneous exterior region~2, with parameters
$(\varepsilon_2,\mu_2,k_2)$, as shown in Fig.~\ref{fig:geometry}.
The unit normal $\hat{\mathbf n}$ points from region~1 to region~2.
For any vector $\mathbf v$, its tangential component is
$\mathbf v_{\tan}=-\hat{\mathbf n}\times(\hat{\mathbf n}\times\mathbf v)$.
By Love's equivalence principle, the equivalent electric and magnetic surface currents are defined by
\begin{equation}
  \label{eq:eqcurrents}
  \begin{aligned}
    \mathbf J_1&=-\hat{\mathbf n}\times\mathbf H_1,
    &\mathbf M_1&=\hat{\mathbf n}\times\mathbf E_1,\\
    \mathbf J_2&=\hat{\mathbf n}\times\mathbf H_2,
    &\mathbf M_2&=-\hat{\mathbf n}\times\mathbf E_2.
  \end{aligned}
\end{equation}
Here, $\mathbf E_i$ and $\mathbf H_i$ denote the total fields on side
$i$ of $S$. These definitions imply
\begin{equation}
  \label{eq:fields_as_current_traces}
  \begin{aligned}
    \mathbf E_{1,\tan}&=-\hat{\mathbf n}\times\mathbf M_1,
    &\mathbf H_{1,\tan}&=\hat{\mathbf n}\times\mathbf J_1,\\
    \mathbf E_{2,\tan}&=\hat{\mathbf n}\times\mathbf M_2,
    &\mathbf H_{2,\tan}&=-\hat{\mathbf n}\times\mathbf J_2.
  \end{aligned}
\end{equation}

The electric- and magnetic-field representation operators retain the
forms
\begin{align}
  \mathcal L_{i}\{\mathbf X\}
    &=\int_S\left[
      \mathbf X'G_i
      -\frac{1}{k_i^2}(\nabla'_S\cdot\mathbf X')\nabla'G_i
      \right]\mathrm dS',
      \label{eq:Loperator}\\
  \mathcal K_{i}\{\mathbf X\}
    &=\operatorname{p.v.}\!\int_S
      \mathbf X'\times\nabla'G_i\,\mathrm dS',
      \label{eq:Koperator}
\end{align}
where $\mathbf X'=\mathbf X(\mathbf r')$, $i\in\{1,2\}$, and
\begin{equation}
  \label{eq:green_function}
  G_i(\mathbf r,\mathbf r')
  =\frac{e^{-jk_i|\mathbf r-\mathbf r'|}}
    {4\pi|\mathbf r-\mathbf r'|},
  \qquad k_i^2=\omega^2\mu_i\varepsilon_i.
\end{equation}
The notation $\operatorname{p.v.}$ denotes the surface principal value.
The subscript $i$ identifies the medium through $G_i$ and $k_i$.
Tangential projections of these operators are used in the boundary
integral equations below.

\subsection{GSTCs to Tangential Fields Difference}

We neglect the normal components of the electric and magnetic surface polarizations. Under this assumption, the GSTCs relate the sheet currents to the average tangential fields through the constitutive relation
\cite{BudhuGrbic+2021+4075+4112,PfeifferGrbic2014optimal}
\begin{equation}
  \label{eq:GSTC_currents_avg_fields}
  \begin{bmatrix}\mathbf J_S\\ \mathbf M_S\end{bmatrix}
  =
  \underbrace{\begin{bmatrix}
    \mathbf Y&\boldsymbol{\chi}\\
    \boldsymbol{\gamma}&\mathbf Z
  \end{bmatrix}}_{\boldsymbol{\Lambda}}
  \begin{bmatrix}
    \mathbf E_{\mathrm{avg},\tan}\\
    \mathbf H_{\mathrm{avg},\tan}
  \end{bmatrix}.
\end{equation}
The constitutive tensors are represented by $2\times2$ matrices in a local tangential basis and may vary over $S$. The electric admittance $\mathbf Y$ has units of siemens (S), the magnetic impedance $\mathbf Z$ has units of ohms ($\Omega$), and the magnetoelectric coupling tensors $\boldsymbol{\chi}$ and $\boldsymbol{\gamma}$ are dimensionless.
With the current convention in \eqref{eq:eqcurrents}, the physical
sheet currents are
\begin{equation}
  \label{eq:sheet_current_jumps}
  \begin{aligned}
    \mathbf J_S&=\mathbf J_1+\mathbf J_2
      =\hat{\mathbf n}\times(\mathbf H_2-\mathbf H_1),\\
    \mathbf M_S&=\mathbf M_1+\mathbf M_2
      =-\hat{\mathbf n}\times(\mathbf E_2-\mathbf E_1).
  \end{aligned}
\end{equation}
The average tangential fields are
\begin{equation}
  \label{eq:average_fields}
  \begin{aligned}
    \mathbf E_{\mathrm{avg},\tan}
      &=\tfrac12(\mathbf E_{1,\tan}+\mathbf E_{2,\tan}),\\
    \mathbf H_{\mathrm{avg},\tan}
      &=\tfrac12(\mathbf H_{1,\tan}+\mathbf H_{2,\tan}).
  \end{aligned}
\end{equation}
Consequently, their rotated traces satisfy
\begin{equation}
  \label{eq:rotated_average_fields}
  \begin{aligned}
    \hat{\mathbf n}\times\mathbf E_{\mathrm{avg},\tan}
      &=\tfrac12(\mathbf M_1-\mathbf M_2),\\
    \hat{\mathbf n}\times\mathbf H_{\mathrm{avg},\tan}
      &=\tfrac12(\mathbf J_2-\mathbf J_1).
  \end{aligned}
\end{equation}

To express the GSTCs in terms of the equivalent currents, we
require the cross product $\hat{\mathbf n}\times$ to act directly
on the average-field vectors. For a tangential tensor $\mathbf T$
and a tangential vector $\mathbf v$, this is accomplished through
the identity
\begin{equation}
  \label{eq:gstc_admittance_untested}
  \hat{\mathbf n}\times(\mathbf T\mathbf v)
  =\mathbf T^\perp(\hat{\mathbf n}\times\mathbf v),
  \qquad
  \mathbf T^\perp:=
  -\hat{\mathbf n}\times\mathbf T\,\hat{\mathbf n}\times.
\end{equation}
Here, $\mathbf T^\perp$ denotes the rotated tangential tensor.
The identity follows directly from
$\hat{\mathbf n}\times(\hat{\mathbf n}\times\mathbf v)=-\mathbf v$.
It allows the rotated average fields to be replaced by the
current differences in \eqref{eq:rotated_average_fields}. Applying \eqref{eq:gstc_admittance_untested} to both sides of
\eqref{eq:GSTC_currents_avg_fields}, and substituting
\eqref{eq:sheet_current_jumps} and \eqref{eq:rotated_average_fields},
gives an expression for the tangential field discontinuities in terms of the equivalent current densities and the constitutive surface material parameter tensors
\begingroup
\small
\begin{align}
  \mathbf H_{2,\tan}-\mathbf H_{1,\tan}
    &=
    \tfrac12\mathbf Y^\perp(\mathbf M_2-\mathbf M_1)
    +\tfrac12\boldsymbol{\chi}^\perp
      (\mathbf J_1-\mathbf J_2),
    \label{eq:H_jump_currents}\\
  \mathbf E_{2,\tan}-\mathbf E_{1,\tan}
    &=
    \tfrac12\boldsymbol{\gamma}^\perp(\mathbf M_1-\mathbf M_2)
    +\tfrac12\mathbf Z^\perp(\mathbf J_2-\mathbf J_1).
    \label{eq:E_jump_currents}
\end{align}
\endgroup

Next, an analogous expression is derived for the tangential field sums and by combining it with the difference form above, each tangential total field can be expressed solely in terms of the equivalent current densities and the constitutive material parameter tensors.

\subsection{GSTCs to Tangential Fields Sum}

Assuming that $\boldsymbol{\Lambda}$ is invertible at each point of
$S$, write
\begin{equation}
  \label{eq:inverse_constitutive_matrix}
  \boldsymbol{\Lambda}^{-1}
  =\begin{bmatrix}
    \mathbf Y'&\boldsymbol{\chi}'\\
    \boldsymbol{\gamma}'&\mathbf Z'
  \end{bmatrix}.
\end{equation}
The primed tensors are the blocks of the inverse of the full
constitutive matrix. The inverse GSTC relation is therefore
\begin{equation}
  \label{eq:currents_fields_gstc}
  \begin{bmatrix}
    \mathbf E_{\mathrm{avg},\tan}\\
    \mathbf H_{\mathrm{avg},\tan}
  \end{bmatrix}
  =\boldsymbol{\Lambda}^{-1}
  \begin{bmatrix}
    \mathbf J_1+\mathbf J_2\\
    \mathbf M_1+\mathbf M_2
  \end{bmatrix}.
\end{equation}
This is the same constitutive law as
\eqref{eq:GSTC_currents_avg_fields}, expressed in inverse form.
Following an analogous procedure as above, it yields the tangential field sums in terms of the equivalent current densities and constitutive material parameter tensors.
\begingroup
\small
\begin{align}
  \mathbf E_{1,\tan}+\mathbf E_{2,\tan}
    &=2\big[\mathbf Y'(\mathbf J_1+\mathbf J_2)
    +\boldsymbol{\chi}'(\mathbf M_1+\mathbf M_2)\big],
    \label{eq:E_sum}\\
  \mathbf H_{1,\tan}+\mathbf H_{2,\tan}
    &=2\big[\boldsymbol{\gamma}'(\mathbf J_1+\mathbf J_2)
    +\mathbf Z'(\mathbf M_1+\mathbf M_2)\big].
    \label{eq:H_sum}
\end{align}
\endgroup

Following the field--current construction in \cite{budhu2026sie},
we extend the relations to a bianisotropic sheet.
Combining the electric-field sum \eqref{eq:E_sum} with the
electric-field difference \eqref{eq:E_jump_currents} gives the tangential
electric fields on the two sides:
\begingroup
\small
\begin{align}
  \mathbf E_{1,\tan}
    &=
    \big(\mathbf Y'+\tfrac14\mathbf Z^\perp\big)\mathbf J_1
    +\big(\boldsymbol{\chi}'-\tfrac14\boldsymbol{\gamma}^\perp\big)\mathbf M_1
    \nonumber\\
    &\quad+
    \big(\mathbf Y'-\tfrac14\mathbf Z^\perp\big)\mathbf J_2
    +\big(\boldsymbol{\chi}'+\tfrac14\boldsymbol{\gamma}^\perp\big)\mathbf M_2,
    \label{eq:E1_currents}\\
  \mathbf E_{2,\tan}
    &=
    \big(\mathbf Y'-\tfrac14\mathbf Z^\perp\big)\mathbf J_1
    +\big(\boldsymbol{\chi}'+\tfrac14\boldsymbol{\gamma}^\perp\big)\mathbf M_1
    \nonumber\\
    &\quad+
    \big(\mathbf Y'+\tfrac14\mathbf Z^\perp\big)\mathbf J_2
    +\big(\boldsymbol{\chi}'-\tfrac14\boldsymbol{\gamma}^\perp\big)\mathbf M_2.
    \label{eq:E2_currents}
\end{align}
\endgroup
Similarly, combining the magnetic-field sum \eqref{eq:H_sum} with
the magnetic-field difference \eqref{eq:H_jump_currents} yields
\begingroup
\small
\begin{align}
  \mathbf H_{1,\tan}
    &=
    \big(\boldsymbol{\gamma}'-\tfrac14\boldsymbol{\chi}^\perp\big)\mathbf J_1
    +\big(\mathbf Z'+\tfrac14\mathbf Y^\perp\big)\mathbf M_1
    \nonumber\\
    &\quad+
    \big(\boldsymbol{\gamma}'+\tfrac14\boldsymbol{\chi}^\perp\big)\mathbf J_2
    +\big(\mathbf Z'-\tfrac14\mathbf Y^\perp\big)\mathbf M_2,
    \label{eq:H1_currents}\\
  \mathbf H_{2,\tan}
    &=
    \big(\boldsymbol{\gamma}'+\tfrac14\boldsymbol{\chi}^\perp\big)\mathbf J_1
    +\big(\mathbf Z'-\tfrac14\mathbf Y^\perp\big)\mathbf M_1
    \nonumber\\
    &\quad+
    \big(\boldsymbol{\gamma}'-\tfrac14\boldsymbol{\chi}^\perp\big)\mathbf J_2
    +\big(\mathbf Z'+\tfrac14\mathbf Y^\perp\big)\mathbf M_2.
    \label{eq:H2_currents}
\end{align}
\endgroup

\subsection{Interior and Exterior Boundary Integral Equations}

The preceding GSTC relations express the tangential components
of the total fields on each side of $S$ in terms of the equivalent
currents. To determine these currents,
we now require those fields to agree with the surface-integral
representations in each homogeneous region.

Allowing impressed sources in either or both regions, let
$(\mathbf E_i^{\mathrm{inc}},\mathbf H_i^{\mathrm{inc}})$ denote the
fields produced by the sources in region~$i$ in the corresponding
unbounded homogeneous medium, $i\in\{1,2\}$. These incident fields
vanish when the corresponding region contains no impressed sources.
Taking the tangential boundary limits of the surface-equivalence
representations yields the following SIEs for $i\in\{1,2\}$
\cite{Medgyesi-Mitschang:94,gibson2021method}:
\begin{align}
  \big[j\omega\mu_i\mathcal L_i[\mathbf J_i]
    +\mathcal K_i[\mathbf M_i]\big]_{\tan}
    +\tfrac12\mathbf E_{i,\tan}&=\mathbf E_{i,\tan}^{\mathrm{inc}},
    \label{eq:sie_electric}\\
  \big[-\mathcal K_i[\mathbf J_i]
    +j\omega\varepsilon_i\mathcal L_i[\mathbf M_i]\big]_{\tan}
    +\tfrac12\mathbf H_{i,\tan}&=\mathbf H_{i,\tan}^{\mathrm{inc}}.
    \label{eq:sie_magnetic}
\end{align}
The half-trace terms account for the limiting values of the surface
potentials associated with $\mathcal K_i$. Their signs follow directly from
\eqref{eq:fields_as_current_traces}; both regions have a positive
half-trace term when the equations are written in terms of the total
tangential fields.

\subsection{Coupled Integral Equation System}

We now combine the two preceding results by substituting the GSTC
field--current relations \eqref{eq:E1_currents}--\eqref{eq:H2_currents}
into the interior and exterior SIEs
\eqref{eq:sie_electric}--\eqref{eq:sie_magnetic}. This yields a
continuous system whose only unknowns are the four equivalent surface
currents, from which the electromagnetic response of the metasurface
can be determined. We present this system in block form to distinguish
the integral operators for the two media from the local GSTC coupling
between the two regions.

Define the current and excitation vectors as
\begin{equation}
  \label{eq:unknown_and_excitation_vectors}
  \mathbf x=
    \begin{bmatrix}\mathbf J_1\\ \mathbf M_1\\
      \mathbf J_2\\ \mathbf M_2\end{bmatrix},
  \qquad
  \mathbf b=
    \begin{bmatrix}
      \mathbf E_{1,\tan}^{\mathrm{inc}}\\
      \mathbf H_{1,\tan}^{\mathrm{inc}}\\
      \mathbf E_{2,\tan}^{\mathrm{inc}}\\
      \mathbf H_{2,\tan}^{\mathrm{inc}}\end{bmatrix}.
\end{equation}
For each medium $i\in\{1,2\}$, define the integral operator
$\mathbf C^{(i)}$ by
\begin{equation}
  \label{eq:regional_integral_operator}
  \mathbf C^{(i)}
    \begin{bmatrix}\mathbf J_i\\ \mathbf M_i\end{bmatrix}
  :=
  \begin{bmatrix}
    \big[j\omega\mu_i\mathcal L_{i}[\mathbf J_i]
      +\mathcal K_{i}[\mathbf M_i]\big]_{\tan}\\
    \big[-\mathcal K_{i}[\mathbf J_i]
      +j\omega\varepsilon_i\mathcal L_{i}[\mathbf M_i]\big]_{\tan}
  \end{bmatrix}.
\end{equation}
Its block-diagonal assembly is
\begin{equation}
  \label{eq:matrix_AC_continuous}
  \mathbf A_C=
  \begin{bmatrix}
    \mathbf C^{(1)}&\mathbf0\\
    \mathbf0&\mathbf C^{(2)}
  \end{bmatrix}.
\end{equation}
These SIEs can then be collected while retaining the tangential
fields explicitly:
\begin{equation}
  \label{eq:regional_sies_with_fields}
  \mathbf A_C\mathbf x+\frac12
  \begin{bmatrix}
    \mathbf E_{1,\tan}\\
    \mathbf H_{1,\tan}\\
    \mathbf E_{2,\tan}\\
    \mathbf H_{2,\tan}
  \end{bmatrix}
  =\mathbf b.
\end{equation}
The GSTC relations \eqref{eq:E1_currents}--\eqref{eq:H2_currents}
express this field vector in terms of the same current vector:
\begin{equation}
  \label{eq:gstc_field_vector}
  \begin{bmatrix}
    \mathbf E_{1,\tan}\\
    \mathbf H_{1,\tan}\\
    \mathbf E_{2,\tan}\\
    \mathbf H_{2,\tan}
  \end{bmatrix}
  =
  \begin{bmatrix}
    \mathbf D_+&\mathbf D_-\\
    \mathbf D_-&\mathbf D_+
  \end{bmatrix}\mathbf x,
\end{equation}
where the local tensor blocks collect the field--current coefficients:
\begin{equation}
  \label{eq:local_field_current_blocks}
  \mathbf D_\pm=
  \begin{bmatrix}
    \mathbf Y'\pm\tfrac14\mathbf Z^\perp&
    \boldsymbol{\chi}'\mp\tfrac14\boldsymbol{\gamma}^\perp\\
    \boldsymbol{\gamma}'\mp\tfrac14\boldsymbol{\chi}^\perp&
    \mathbf Z'\pm\tfrac14\mathbf Y^\perp
  \end{bmatrix}.
\end{equation}
Substituting \eqref{eq:gstc_field_vector} into
\eqref{eq:regional_sies_with_fields} replaces the tangential field
vector by its current representation:
\begin{equation}
  \label{eq:matrix_AM_compact}
  \left[
    \mathbf A_C+
    \underbrace{
      \frac12
      \begin{bmatrix}
        \mathbf D_+&\mathbf D_-\\
        \mathbf D_-&\mathbf D_+
      \end{bmatrix}
    }_{\mathbf A_M}
  \right]\mathbf x=\mathbf b.
\end{equation}
Equivalently, the coupled continuous system is
\begin{equation}
  \label{eq:final_system_untested}
  (\mathbf A_C+\mathbf A_M)\mathbf x=\mathbf b.
\end{equation}
The block-diagonal operator $\mathbf A_C$ contains the integral
contributions associated with the scattered fields generated by the
equivalent currents in each homogeneous medium. The operator
$\mathbf A_M$ represents the total tangential-field contribution
through the GSTCs, coupling the currents on the two sides of the sheet.
An alternative projector-based derivation of
\eqref{eq:final_system_untested} is given in~\cite{farinas2026_sie-gstc}.

\section{Method of Moments Discretization}
\label{sec:mom_discretization}

To solve the continuous system \eqref{eq:final_system_untested} numerically, we use the method of moments (MoM). The four equivalent surface currents are expanded in RWG basis functions \cite{rao1982electromagnetic}, and the same functions are used for Galerkin testing. This yields a finite matrix system for the current expansion coefficients.

\subsection{Basis Expansion and Operator Testing}
Using the RWG basis functions introduced above, we expand the four
equivalent currents in terms of unknown coefficients and apply
Galerkin testing to \eqref{eq:final_system_untested}. This defines the
coefficient and excitation vectors and the matrix contributions of
the integral operators and GSTC coupling.

Let the closed surface $S$ be discretized into $N_f$ triangular faces
and $N_e$ edges. Each edge defines one RWG basis function
$\mathbf f_n(\mathbf r)$, supported on the two adjacent triangles.
The current approximations are
\begin{equation}
  \label{eq:rwg_current_expansions}
  \begin{aligned}
    \mathbf J_i(\mathbf r)&\approx
      \sum_{n=1}^{N_e}I_{i,n}^{J}\mathbf f_n(\mathbf r),\\
    \mathbf M_i(\mathbf r)&\approx
      \sum_{n=1}^{N_e}I_{i,n}^{M}\mathbf f_n(\mathbf r),
  \end{aligned}
  \qquad i\in\{1,2\}.
\end{equation}
The superscripts $J$ and $M$ distinguish the electric- and
magnetic-current coefficients. Collecting the coefficients into
$N_e$-component vectors $\mathbf I_i^J$ and $\mathbf I_i^M$, we define
the full coefficient vector and the tested excitation vector as
\begin{equation}
  \label{eq:mom_coefficient_excitation_vectors}
  \mathbf I=
  \begin{bmatrix}
    \mathbf I_1^J\\ \mathbf I_1^M\\
    \mathbf I_2^J\\ \mathbf I_2^M
  \end{bmatrix},
  \qquad
  \mathbf V=
  \begin{bmatrix}
    \mathbf V_{E,1}\\ \mathbf V_{H,1}\\
    \mathbf V_{E,2}\\ \mathbf V_{H,2}
  \end{bmatrix}.
\end{equation}
The excitation-vector entries are obtained by testing the prescribed
incident fields with $\mathbf f_m$, $m=1,\ldots,N_e$:
\begin{align}
  (\mathbf V_{E,i})_m
    &=\int_S\mathbf f_m\cdot
      \mathbf E_{i,\tan}^{\mathrm{inc}}\,\mathrm dS,
      \label{eq:mom_electric_excitation}\\
  (\mathbf V_{H,i})_m
    &=\int_S\mathbf f_m\cdot
      \mathbf H_{i,\tan}^{\mathrm{inc}}\,\mathrm dS.
      \label{eq:mom_magnetic_excitation}
\end{align}

Testing the integral operators with $\mathbf f_m$ gives
the matrices $\mathcal{TL}_i$ and $\mathcal{TK}_i$, with entries
\begin{align}
  (\mathcal{TL}_i)_{mn}
    &=\int_S\mathbf f_m\cdot
      \mathcal L_i[\mathbf f_n]\,\mathrm dS,
      \label{eq:tested_L_entries}\\
  (\mathcal{TK}_i)_{mn}
    &=\int_S\mathbf f_m\cdot
      \mathcal K_i[\mathbf f_n]\,\mathrm dS.
      \label{eq:tested_K_entries}
\end{align}
The tangential projections are implicit because the testing functions
are tangential to $S$. The matrix contribution of $\mathbf A_C$
preserves its block-diagonal structure:
\begin{equation}
  \label{eq:matrix_AC_discrete}
  \matZ_C=
  \begin{bmatrix}
    \matZ_C^{(1)}&\mathbf0\\
    \mathbf0&\matZ_C^{(2)}
  \end{bmatrix},
\end{equation}
where
\begin{equation}
  \label{eq:mom_medium_block}
  \matZ_C^{(i)}=
  \begin{bmatrix}
    j\omega\mu_i\mathcal{TL}_i&\mathcal{TK}_i\\
    -\mathcal{TK}_i&j\omega\varepsilon_i\mathcal{TL}_i
  \end{bmatrix}.
\end{equation}
The resulting $4N_e\times4N_e$ linear system is
\begin{equation}
  \label{eq:mom_final_system}
  (\matZ_C+\matZ_M)\mathbf I=\mathbf V,
\end{equation}
where $\matZ_M$ is obtained by testing $\mathbf A_M$ and contains
the GSTC coupling described in the next section. We denote the assembled MoM matrix
by $\matZ=\matZ_C+\matZ_M$; bold sans-serif notation distinguishes
these matrices from the local sheet-impedance tensor $\mathbf Z$.

\subsection{Assembly of the GSTC Coupling Matrix}
\begin{figure}[htbp]
    \centering
    \begin{tikzpicture}[x=1cm, y=1cm, >=Latex,
        every node/.style={font=\footnotesize},
        mesh edge/.style={draw=black!65, line width=0.45pt},
        rwg support/.style={draw=blue!65!black, densely dashed,
            line width=0.8pt},
        tangent/.style={->, orange!80!black, line width=0.9pt}]
        \coordinate (P) at (2.0,1.0);
        \coordinate (A) at (0.0,0.9);
        \coordinate (B) at (1.0,2.0);
        \coordinate (C) at (2.7,2.1);
        \coordinate (D) at (4.1,1.25);
        \coordinate (E) at (3.0,0.05);
        \coordinate (F) at (1.1,-0.1);
        \fill[green!12] (P) -- (A) -- (B) -- cycle;
        \fill[blue!16] (P) -- (B) -- (C) -- cycle;
        \fill[orange!18] (P) -- (C) -- (D) -- cycle;
        \fill[violet!12] (P) -- (D) -- (E) -- cycle;
        \fill[yellow!18] (P) -- (E) -- (F) -- cycle;
        \fill[cyan!12] (P) -- (F) -- (A) -- cycle;
        \draw[mesh edge] (A) -- (B) -- (C) -- (D) -- (E) -- (F) -- cycle;
        \foreach \vertex in {A,B,C,D,E,F}
            \draw[mesh edge] (P) -- (\vertex);
        \draw[rwg support] (P) -- (B) -- (C) -- (D) -- cycle;
        \draw[blue!65!black, line width=1.6pt] (P) -- (C);
        \node at (1.85,1.68) {$f$};
        \node[fill=white, inner sep=1pt] at (2.73,1.48) {$e_n$};
        \node[align=center] at (1.9,2.85)
            {Face $f$:\\
             $\{\mathbf Y_f,\boldsymbol\chi_f,
                 \boldsymbol\gamma_f,\mathbf Z_f\}$};
        \draw[black!55, line width=0.45pt]
            (1.9,2.43) -- (1.9,2.23) -- (1.65,1.85);
        \draw[rwg support] (0.55,-0.48) -- (1.15,-0.48);
        \node[anchor=west] at (1.23,-0.48) {Support of $\mathbf f_n$};
        \node at (2.05,-0.95) {(a) Face tensors and RWG support};

        \coordinate (O) at (6.9,1.2);
        \coordinate (U) at (6.42,1.865);
        \coordinate (V) at (8.72,1.06);
        \coordinate (W) at (5.56,0.675);
        \fill[blue!16] (U) -- (V) -- (W) -- cycle;
        \draw[mesh edge] (U) -- (V) -- (W) -- cycle;
        \node at (6.65,1.53) {$f$};
        \fill (O) circle (1.2pt);
        \draw[->, red!75!black, line width=0.9pt]
            (O) -- ++(0,0.95) node[above] {$\hat{\mathbf n}_f$};
        \draw[tangent] (O) -- ++(0.85,-0.2975)
            node[below right, yshift=-2pt] {$\hat{\mathbf u}_f$};
        \draw[tangent] (O) -- ++(-0.51,-0.425)
            node[below] {$\hat{\mathbf v}_f$};
        \node at (6.9,-0.95) {(b) Local basis on face $f$};
    \end{tikzpicture}
    \caption{Surface discretization and local coordinates.
    (a) A mesh patch with a set of surface parameter tensors assigned
    to each face. The highlighted edge $e_n$ defines an RWG function
    $\mathbf f_n$ supported on the two triangles enclosed by the dashed
    outline. (b) Local orthonormal basis on face $f$, with tangent
    vectors $\hat{\mathbf u}_f$, $\hat{\mathbf v}_f$ and normal
    $\hat{\mathbf n}_f$.}
    \label{fig:basis_vectors}
\end{figure}
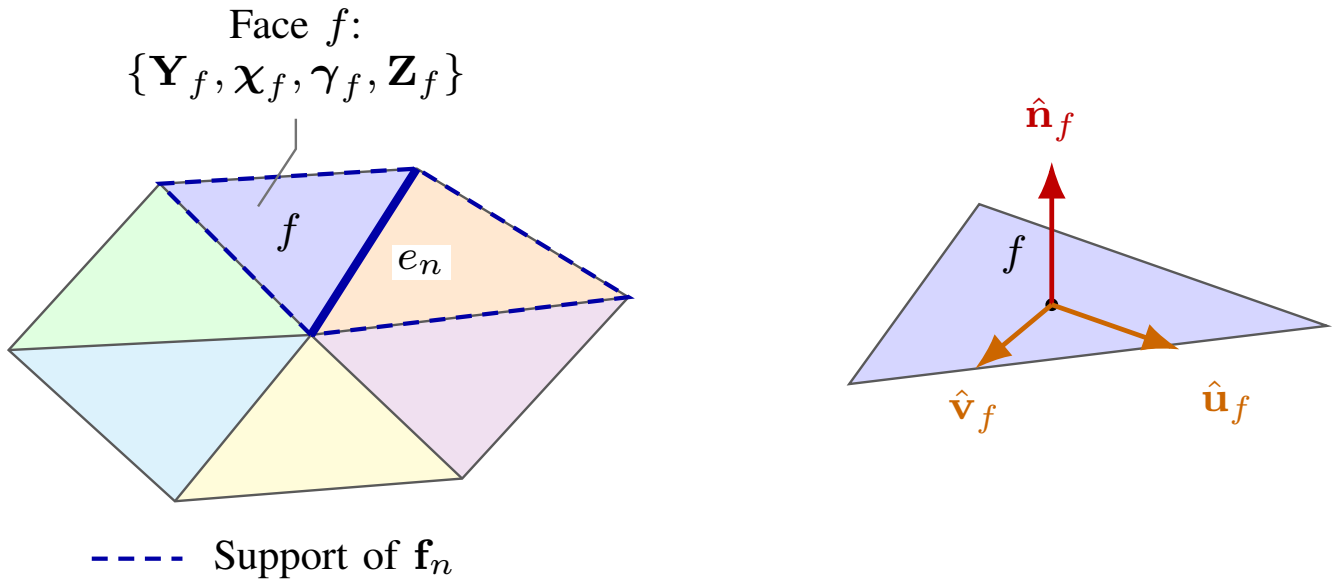

We now consider the assembly of the GSTC contribution $\matZ_M$
for prescribed surface tensors. The metasurface parameters are
represented as piecewise constant tensors on the triangular mesh,
with each face $f$ assigned a set
$\{\mathbf Y_f,\boldsymbol\chi_f,\boldsymbol\gamma_f,\mathbf Z_f\}$.
There are therefore $4N_f$ surface parameter tensors; the primed and
rotated tensors are derived from these through
\eqref{eq:inverse_constitutive_matrix} and
\eqref{eq:gstc_admittance_untested}, respectively.
In contrast, the equivalent currents are expanded in RWG basis
functions associated with mesh edges, as illustrated in
Fig.~\ref{fig:basis_vectors}(a). Assembling $\matZ_M$
therefore requires evaluating the tensor-weighted inner products
between the testing and basis functions over their common support.

In the ordering of \eqref{eq:mom_coefficient_excitation_vectors},
$\matZ_M$ consists of a $4\times4$ array of blocks, each of size
$N_e\times N_e$. Let $\mathbf A_M^{ab}$ denote the tensor block in
row $a$ and column $b$ of the local operator in
\eqref{eq:matrix_AM_compact}, including its factor of $1/2$.
Galerkin testing gives
\begin{equation}
  \label{eq:tested_AM_entries}
  \big(\matZ_M^{ab}\big)_{mn}
  =\int_S\mathbf f_m\cdot
    \big(\mathbf A_M^{ab}(\mathbf r)\mathbf f_n\big)\,\mathrm dS,
\end{equation}
where $a,b=1,\ldots,4$ and $m,n=1,\ldots,N_e$.
Each block can thus be expressed as a linear combination of
tensor-weighted mass matrices, defined by
\begin{equation}
  \label{eq:tensor_mass_entries}
  \big(\mathcal M[\mathbf T]\big)_{mn}
  =\int_S\mathbf f_m\cdot
    \big(\mathbf T(\mathbf r)\mathbf f_n\big)\,\mathrm dS.
\end{equation}

To evaluate \eqref{eq:tensor_mass_entries}, the face tensors and
the RWG functions must be expressed in the same coordinate system.

On each face $f$, the surface parameter tensors are specified in an
orthonormal tangential basis
$(\hat{\mathbf u}_f,\hat{\mathbf v}_f)$, as illustrated in
Fig.~\ref{fig:basis_vectors}(b). Both tangent unit vectors have three
Cartesian components:
\[
  \hat{\mathbf u}_f=(u_{x,f},u_{y,f},u_{z,f})^T,
  \qquad
  \hat{\mathbf v}_f=(v_{x,f},v_{y,f},v_{z,f})^T.
\]
A generic tensor in this basis is
\begin{equation}
    \mathbf T_f^{\mathrm{loc}} =
    \begin{pmatrix} T_{uu,f} & T_{uv,f} \\ T_{vu,f} & T_{vv,f} \end{pmatrix}.
\end{equation}
The RWG functions are represented in global Cartesian coordinates.
We therefore embed the local $2\times2$ tensor in a $3\times3$
Cartesian representation using the $3\times2$ matrix
\begin{equation}
    \mathbf R_f = [\hat{\mathbf u}_f \quad \hat{\mathbf v}_f] =
    \begin{pmatrix} 
    u_{x,f} & v_{x,f} \\
    u_{y,f} & v_{y,f} \\
    u_{z,f} & v_{z,f}
    \end{pmatrix}.
\end{equation}
On each face $f$, the tangential RWG function can be expressed in
the local basis through its components
$\mathbf f_n\cdot\hat{\mathbf u}_f$ and
$\mathbf f_n\cdot\hat{\mathbf v}_f$. These components are collected
in the two-component vector $\mathbf R_f^T\mathbf f_n$.
The local tensor acts on this vector, and multiplication by
$\mathbf R_f$ expresses the result in global Cartesian coordinates.
The corresponding Cartesian tensor is therefore
\begin{equation}
    \mathbf T_f^{\mathrm{cart}}
    =\mathbf R_f\mathbf T_f^{\mathrm{loc}}\mathbf R_f^T.
\end{equation}

Here, $\mathrm{loc}$ denotes the $2\times2$ representation in the
local tangential basis, and $\mathrm{cart}$ denotes the $3\times3$
representation of the same surface tensor in global Cartesian
coordinates. Consistent with the assumed tangential surface response,
the columns of $\mathbf R_f$ lie in the face tangent plane, so the
resulting vector has zero normal component. A purely normal input is
also mapped to zero, since $\mathbf R_f^T\hat{\mathbf n}_f=\mathbf0$
and hence $\mathbf T_f^{\mathrm{cart}}\hat{\mathbf n}_f=\mathbf0$.
The primed tensors are embedded in the same way.

For the rotated tensors in \eqref{eq:gstc_admittance_untested}, the
operator $\hat{\mathbf n}_f\times(\cdot)$ is represented by the
skew-symmetric cross-product matrix associated with the face normal:
\begin{equation}
    [\hat{\mathbf n}_f]_\times = \begin{pmatrix}
    0 & -n_{z,f} & n_{y,f} \\
    n_{z,f} & 0 & -n_{x,f} \\
    -n_{y,f} & n_{x,f} & 0
    \end{pmatrix},
\end{equation}
so that
\begin{equation}
  \big(\mathbf T_f^\perp\big)^{\mathrm{cart}}
  =-[\hat{\mathbf n}_f]_\times\mathbf T_f^{\mathrm{cart}}
    [\hat{\mathbf n}_f]_\times.
\end{equation}
In \eqref{eq:tensor_mass_entries}, $\mathbf T(\mathbf r)$ denotes
the appropriate Cartesian tensor on the face containing $\mathbf r$.

Using the linearity of $\mathcal M[\cdot]$, the tested GSTC operator
has the following block structure, retaining the factor of $1/2$
from \eqref{eq:matrix_AM_compact}:
\begin{equation}
   \label{eq:matrix_AM_discrete}
   \matZ_M = \frac{1}{2}
   \begin{bmatrix}
      \matZ_+&\matZ_-\\
      \matZ_-&\matZ_+
   \end{bmatrix},
\end{equation}
where the $2N_e\times2N_e$ blocks are
\[
  \matZ_\pm=
  \begin{bmatrix}
    \mathcal M[\mathbf Y'\pm\tfrac14\mathbf Z^\perp]&
    \mathcal M[\boldsymbol\chi'\mp\tfrac14\boldsymbol\gamma^\perp]\\[4pt]
    \mathcal M[\boldsymbol\gamma'\mp\tfrac14\boldsymbol\chi^\perp]&
    \mathcal M[\mathbf Z'\pm\tfrac14\mathbf Y^\perp]
  \end{bmatrix}.
\]

For an RWG basis function associated with edge $e_n$, the two
adjacent faces generally carry different surface parameter tensors.
The piecewise constant approximation applies separately to each
face; it does not require the tensors to be constant over the full
support of the RWG function. Accordingly, the tensor-weighted
integrals in \eqref{eq:tensor_mass_entries} are assembled from
individual face contributions, using the tensor assigned to each
face within the common support of the testing and basis functions.
Splitting each RWG function into its $+$ and $-$
triangles yields four testing--source combinations:
$(+,+)$, $(+,-)$, $(-,+)$, and $(-,-)$.
In the RWG discretization of a local surface operator such as \(\mathbf A_M\), only triangles shared by the supports of the testing and source functions contribute to a matrix entry. The surviving contributions are added to the global
edge-pair entry $(m,n)$ of the corresponding tensor-weighted mass
matrix in \eqref{eq:tensor_mass_entries}.

\section{Surface Parameter Synthesis from Prescribed Fields}
\label{sec:surface_parameter_synthesis}

The preceding section described the assembly of the MoM system for
prescribed surface parameter tensors. To design a metasurface that
realizes a desired field transformation, these tensors must first be
determined from the specified fields on its two sides. This section
develops that synthesis procedure.

The prescribed field transformation must also be considered together
with the desired properties of the metasurface. In particular,
reciprocity, passivity, and losslessness constrain the admissible
surface parameters and are important considerations when seeking a
practical implementation \cite{achouri2021electromagnetic}.
We first describe the extraction of reciprocal complex tensors from
prescribed boundary fields, followed by reciprocal lossless synthesis
and its omega-type bi-isotropic specialization.

\subsection{General Reciprocal Parameter Extraction}

To determine the surface parameters, we start from the same GSTC
relations used in the forward problem. During the MoM solve, the
surface tensors are known and we solve for the equivalent currents.
For synthesis, we prescribe the total fields on the two sides of
the sheet and seek the surface tensors that produce those fields.
We may prescribe several field transformations, indexed by
$s=1,\ldots,N_t$, which must share the same surface tensors.

The extraction is performed independently at one sampling point
associated with each mesh face. At each point, all prescribed fields
are expressed in the same oriented orthonormal tangential basis.
For transformation $s$, the field averages
$\mathbf E_{\mathrm{avg},\tan}^{(s)}$ and
$\mathbf H_{\mathrm{avg},\tan}^{(s)}$, and the sheet currents
$\mathbf J_S^{(s)}$ and $\mathbf M_S^{(s)}$, are obtained from
\eqref{eq:average_fields} and \eqref{eq:sheet_current_jumps}.
All field and current vectors below contain their two components in
the local tangential basis. For brevity, the face index is omitted.
For each prescribed transformation, the GSTC relation
\eqref{eq:GSTC_currents_avg_fields} gives
\begin{equation}
  \label{eq:synthesis_gstc_per_transformation}
  \begin{aligned}
    \mathbf J_S^{(s)}
      &=\mathbf Y\mathbf E_{\mathrm{avg},\tan}^{(s)}
        +\boldsymbol\chi\mathbf H_{\mathrm{avg},\tan}^{(s)},\\
    \mathbf M_S^{(s)}
      &=\boldsymbol\gamma\mathbf E_{\mathrm{avg},\tan}^{(s)}
        +\mathbf Z\mathbf H_{\mathrm{avg},\tan}^{(s)}.
  \end{aligned}
\end{equation}
At this stage, both the field averages and the sheet currents are
known from the prescribed fields. We therefore recast
\eqref{eq:synthesis_gstc_per_transformation} so that the surface
parameter entries become the unknowns. To do this, we collect the
independent tensor entries in a vector and use the known field
components to construct the coefficient matrix.

Reciprocity requires $\mathbf Y=\mathbf Y^T$,
$\mathbf Z=\mathbf Z^T$, and
$\boldsymbol\gamma=-\boldsymbol\chi^T$
\cite{achouri2021electromagnetic}. Each symmetric self-block,
$\mathbf Y$ and $\mathbf Z$, has three independent entries, and
$\boldsymbol\chi$ has four; $\boldsymbol\gamma$ follows from
reciprocity. We collect these ten independent complex coefficients
in the vector
\begin{equation}
  \label{eq:synthesis_parameter_vector}
  \begin{aligned}
    \mathbf q=\big[&Y_{uu},Y_{vv},Y_{uv},Z_{uu},Z_{vv},Z_{uv},\\
                   &\chi_{uu},\chi_{uv},\chi_{vu},\chi_{vv}\big]^T.
  \end{aligned}
\end{equation}
The subscripts $u$ and $v$ refer to the local tangential directions.

We next collect the known field components multiplying each entry
of $\mathbf q$. For transformation $s$, this gives
\begin{equation}
  \label{eq:synthesis_component_system}
  \mathsf C_s\mathbf q=\mathbf d_s,
  \qquad
  \mathbf d_s=\begin{bmatrix}
    J_{S,u}^{(s)}\\ J_{S,v}^{(s)}\\
    M_{S,u}^{(s)}\\ M_{S,v}^{(s)}
  \end{bmatrix}.
\end{equation}
The matrix $\mathsf C_s\in\mathbb C^{4\times10}$ has four rows
corresponding to these four current components. In the coefficient
matrix, $E_{\mathrm{avg},\alpha}^{(s)}$ and
$H_{\mathrm{avg},\alpha}^{(s)}$ denote components of the prescribed
average fields along the local direction $\alpha\in\{u,v\}$.
Since these directions are tangential, the subscript $\tan$ is
omitted from the scalar entries.
Collecting the coefficients in the order of
\eqref{eq:synthesis_parameter_vector} gives the matrix, whose
transpose is
\begingroup
\setlength{\arraycolsep}{3pt}
\begin{equation}
  \label{eq:synthesis_coefficient_matrix}
  \mathsf C_s^T=
  \begin{bmatrix}
    E_{\mathrm{avg},u}^{(s)}&0&0&0\\
    0&E_{\mathrm{avg},v}^{(s)}&0&0\\
    E_{\mathrm{avg},v}^{(s)}&E_{\mathrm{avg},u}^{(s)}&0&0\\
    0&0&H_{\mathrm{avg},u}^{(s)}&0\\
    0&0&0&H_{\mathrm{avg},v}^{(s)}\\
    0&0&H_{\mathrm{avg},v}^{(s)}&H_{\mathrm{avg},u}^{(s)}\\
    H_{\mathrm{avg},u}^{(s)}&0&-E_{\mathrm{avg},u}^{(s)}&0\\
    H_{\mathrm{avg},v}^{(s)}&0&0&-E_{\mathrm{avg},u}^{(s)}\\
    0&H_{\mathrm{avg},u}^{(s)}&-E_{\mathrm{avg},v}^{(s)}&0\\
    0&H_{\mathrm{avg},v}^{(s)}&0&-E_{\mathrm{avg},v}^{(s)}
  \end{bmatrix}.
\end{equation}
\endgroup
The rows of this transpose follow the ten entries of $\mathbf q$,
and its four columns follow the current components in
\eqref{eq:synthesis_component_system}.

Each prescribed transformation contributes one four-row block
$\mathsf C_s\mathbf q=\mathbf d_s$. Since every block contains the
same unknown parameter vector $\mathbf q$, we stack the blocks to
fit all transformations simultaneously.

The number of equations depends on how many transformations we
prescribe, while the number of unknowns depends on the restrictions
imposed on the surface tensors. For the reciprocal complex model,
each transformation supplies four complex scalar equations for ten
independent complex coefficients. One or two transformations give
an underdetermined system, whereas three or more give an
overdetermined system by equation count. We therefore use a
least-squares formulation that accommodates both cases. The rank
must still be assessed to establish uniqueness, and a nonzero
residual remains when the prescribed transformations are incompatible
with a single reciprocal tensor set.

Before stacking the transformations, we divide the magnetic-current
rows of both $\mathsf C_s$ and $\mathbf d_s$ by a reference impedance
$\eta_{\mathrm{ref}}>0$ to give the residuals consistent units.
Retaining the same symbols for the scaled quantities, we determine
$\mathbf q$ by minimizing
\begin{equation}
  \label{eq:synthesis_least_squares}
  \min_{\mathbf q\in\mathbb C^{10}}
  \sum_{s=1}^{N_t}
  \left\lVert\mathsf C_s\mathbf q-\mathbf d_s\right\rVert_2^2.
\end{equation}
We stack these equations for all prescribed transformations and solve
the resulting system using a singular-value decomposition (SVD)~\cite{golub2013matrix}.

\subsection{Reciprocal Lossless Synthesis}

The preceding extraction does not impose passivity or losslessness.
To realize the prescribed fields with a sheet that neither absorbs
nor generates time-average real power, the normal power flux must
be conserved locally at each surface point. Epstein and
Eleftheriades~\cite{epstein2016arbitrary} established this connection
for passive lossless omega-type bianisotropic sheets in a
two-dimensional TE configuration. Here, we use general tangential
bianisotropic tensors and impose reciprocity and losslessness
directly in the extraction.

Losslessness requires the local map to satisfy
$\boldsymbol\Lambda^\dagger=-\boldsymbol\Lambda$, where $\dagger$
denotes the conjugate transpose. Together with reciprocity, this
gives the parameterization
\begin{equation}
  \label{eq:reciprocal_lossless_surface_map}
  \boldsymbol\Lambda=
  \begin{bmatrix}
    j\mathbf B&\mathbf K\\
    -\mathbf K^T&j\mathbf X
  \end{bmatrix},
\end{equation}
where $\mathbf B$ and $\mathbf X$ are real symmetric $2\times2$
matrices and $\mathbf K$ is a real $2\times2$ matrix
\cite{achouri2021electromagnetic}. We now use the independent entries
of $\mathbf B$, $\mathbf X$, and $\mathbf K$ as the ten real
coefficients in $\mathbf q$, keeping the order of
\eqref{eq:synthesis_parameter_vector}. For this parameterization,
we form $\mathsf C_s$ from \eqref{eq:synthesis_coefficient_matrix}
by multiplying its first six columns by $j$ and leaving the last
four unchanged.

Since the coefficients are real and the prescribed fields are
complex, we separate the real and imaginary parts for each
transformation:
\begin{equation}
  \label{eq:synthesis_real_lossless_system}
  \begin{bmatrix}
    \operatorname{Re}\mathsf C_s\\
    \operatorname{Im}\mathsf C_s
  \end{bmatrix}\mathbf q=
  \begin{bmatrix}
    \operatorname{Re}\mathbf d_s\\
    \operatorname{Im}\mathbf d_s
  \end{bmatrix},
  \qquad \mathbf q\in\mathbb R^{10}.
\end{equation}
We scale and stack these real equations using the same procedure
as above and solve for $\mathbf q$ by SVD. Each transformation
supplies eight real equations, so two transformations
give a $16\times10$ system, whose rank must still be checked for
uniqueness. When reconstructing the tensors, we multiply the entries
of $\mathbf B$ and $\mathbf X$ by $j$ to obtain $\mathbf Y$ and
$\mathbf Z$, while the coupling entries are real.

This parameterization enforces reciprocity and losslessness at the
synthesis frequency. When the prescribed fields are compatible with
this model, the least-squares solution satisfies the GSTCs at the
sampling point up to numerical precision. A violation of local power
conservation necessarily leaves a nonzero fitting residual. For
multiple transformations, the fields must also be compatible with a
common tensor set. The residual must therefore be assessed together
with rank and conditioning.

\subsection{Omega-type bi-isotropic case}
\label{sec:omega_specialization}

The preceding reciprocal lossless model can be restricted to an
omega-type sheet with isotropic tangential electric and magnetic
self-responses~\cite{epstein2016arbitrary,budhu2026sie}.
The GSTCs then depend on three real parameters, $B$, $X$, and $\chi$:
\begin{equation}
  \label{eq:omega_lossless_gstc}
  \begin{bmatrix}
    \mathbf J_S\\ \mathbf M_S
  \end{bmatrix}
  =
  \begin{bmatrix}
    jB\,\mathbf I&-\chi\,\mathbf n\\
    -\chi\,\mathbf n&jX\,\mathbf I
  \end{bmatrix}
  \begin{bmatrix}
    \mathbf E_{\mathrm{avg},\tan}\\
    \mathbf H_{\mathrm{avg},\tan}
  \end{bmatrix}.
\end{equation}
Here, $\mathbf I$ is the tangential identity matrix and
$\mathbf n=\begin{bmatrix}0&-1\\1&0\end{bmatrix}$ represents
$\hat{\mathbf n}\times(\cdot)$ in the oriented local tangential
basis. The off-diagonal blocks describe the coupling between electric
fields and magnetic currents, and between magnetic fields and electric
currents. For this model,
$\mathbf Y=jB\,\mathbf I$, $\mathbf Z=jX\,\mathbf I$, and
$\boldsymbol\chi=\boldsymbol\gamma=-\chi\,\mathbf n$.

The three-parameter vector $\mathbf q=[B,X,\chi]^T$ is fitted by
the real-valued least-squares procedure of
\eqref{eq:synthesis_real_lossless_system}, using unweighted component
residuals. A single transformation yields an $8\times3$ system,
solved by SVD, with uniqueness requiring rank three. The fitted
tensors are assigned facewise. After checking $\boldsymbol\Lambda$
for invertibility, we compute the primed tensors in
\eqref{eq:inverse_constitutive_matrix} and the rotated tensors
needed to assemble $\matZ_M$.

\section{Numerical Validation}
\label{sec:numerical_validation}

Validating numerical solvers for bianisotropic metasurfaces presents a distinct
computational challenge because commercial full-wave electromagnetic software
packages do not natively support zero-thickness generalized sheet transition
conditions (GSTCs) involving the complete set of electric, magnetic, and
magnetoelectric surface tensors. To provide rigorous and independent
verification of the proposed SIE-GSTC formulation, we therefore implement two
complementary reference methods: a semi-analytical spherical vector wave
function (SVWF) solver for closed spherical geometries, and specialized
finite-element method (FEM) formulations for additional comparisons (described
in Appendix~\ref{app:fem_formulation}).

For the spherical benchmarks, an independent semi-analytical reference solution
is obtained using SVWF collocation, generalizing the formulation of Sandeep
and Huang~\cite{Sandeep2019fastSWVF} to distinct homogeneous interior and exterior
media ($\varepsilon_1 \neq \varepsilon_2$) and the complete tangential
bianisotropic surface tensors $(\mathbf{Y}, \boldsymbol{\chi}, \boldsymbol{\gamma}, \mathbf{Z})$.
The exterior scattered fields and the interior source-free correction fields are
expanded in outgoing (Hankel-based) and regular (Bessel-based) SVWFs, respectively,
with the known interior dipole source field included explicitly. Enforcing the
GSTCs \eqref{eq:GSTC_currents_avg_fields}--\eqref{eq:sheet_current_jumps} at a
discrete grid of surface collocation points and projecting onto the local
orthogonal tangential directions $(\hat{\boldsymbol{\theta}}, \hat{\boldsymbol{\phi}})$
yields an overdetermined linear system for the expansion coefficients, which is
solved via weighted least squares. Because the SVWF solver uses an $e^{-j\omega t}$
time convention, source phasors and constitutive tensors are conjugated before
solving, and the resulting fields are conjugated back to match the $e^{+j\omega t}$
convention employed throughout the SIE formulation.

The numerical examples progress from impedance matching with an omega-type
sheet to polarization rotation using the general reciprocal lossless model,
and conclude with an axisymmetric circular-arc spindle. We prescribe the field
transformations using analytical dipole fields in the corresponding homogeneous
media~\cite{jackson1999classical}. For electric dipoles, we specify the position
and effective moment $\mathbf p_{\mathrm{eff}}=\mathbf p/(4\pi\varepsilon)$,
where $\mathbf p$ is the electric dipole moment.

\subsection{Omega Bi-Isotropic Sphere for Dipole Impedance Matching}
\label{sec:omega_matching_example}

The first example considers a dielectric sphere covered by an omega
bi-isotropic metasurface designed for dipole impedance matching. The
sphere has radius $a = 0.7\lambda_0 \approx 20.99$~mm at an operating
frequency of $f = 10$~GHz ($\lambda_0 \approx 29.98$~mm). The interior
is a non-magnetic dielectric with $\varepsilon_{r1} = 7$, and the
surrounding medium is free space ($\varepsilon_{r2} = 1$). The
stipulated interior and exterior fields are generated by centered,
$z$-directed electric dipoles in their respective homogeneous media,
as summarized in Table~\ref{tab:omega_matching_transformation}.

\begin{table}[!ht]
  \caption{Dipole fields defining the stipulated transformation and
  the excitation used in both simulations.}
  \label{tab:omega_matching_transformation}
  \centering
  \begin{tabular}{lcc}
    \hline
    Role & Medium & Relative moment\\
    \hline
    Stipulated interior field & $\varepsilon_{r1}=7$ & $1$\\
    Stipulated exterior field & $\varepsilon_{r2}=1$ & $7^{5/4}\approx11.386$\\
    Simulation excitation & $\varepsilon_{r1}=7$ & $1$\\
    \hline
  \end{tabular}
\end{table}

The exterior effective moment has the same phase as the interior
moment and is scaled by $(k_1/k_2)^2\sqrt{\eta_2/\eta_1}=7^{5/4}$.
This choice conserves normal time-average power pointwise at $r=a$,
as required for the lossless synthesis. In both forward simulations,
only the interior dipole is physically excited; the exterior dipole
defines the target field. The prescribed interior field contains no
reflected contribution and hence the reflectionless metasurface will contain a magnetic response. Since the wave impedance is discontinuous across the metasurface, magnetoelectric coupling is expected. Finally, as there is no polarization rotation or anisotropy required, the metasurface is expected to be isotropic. All together, the field transformation will require an Omega type biisotropic metasurface.  

Applying the reciprocal lossless omega synthesis to these fields
gives surface parameters that are uniform over the sphere, with $\chi_{\text{em}} \approx 0.3812329$,
$Y_{\text{ee}} \approx -j0.00367056$~S, and
$Z_{\text{mm}} \approx -j183.9119\,\Omega$. Both simulations use the
same mesh, with 897 vertices, 1,790 triangular faces, and 2,685 edges.
The SIE-GSTC system therefore has 10,740 unknowns.

For comparison, the bare dielectric sphere is simulated using the
Poggio--Miller--Chang--Harrington--Wu--Tsai (PMCHWT)
formulation~\cite{poggio1973integral}, with the same
$\mathcal L_i$ and $\mathcal K_i$
operators defined in \eqref{eq:Loperator} and \eqref{eq:Koperator}
and the same RWG discretization.

\begin{figure}[t]
  \centering
  \includegraphics[width=\columnwidth]{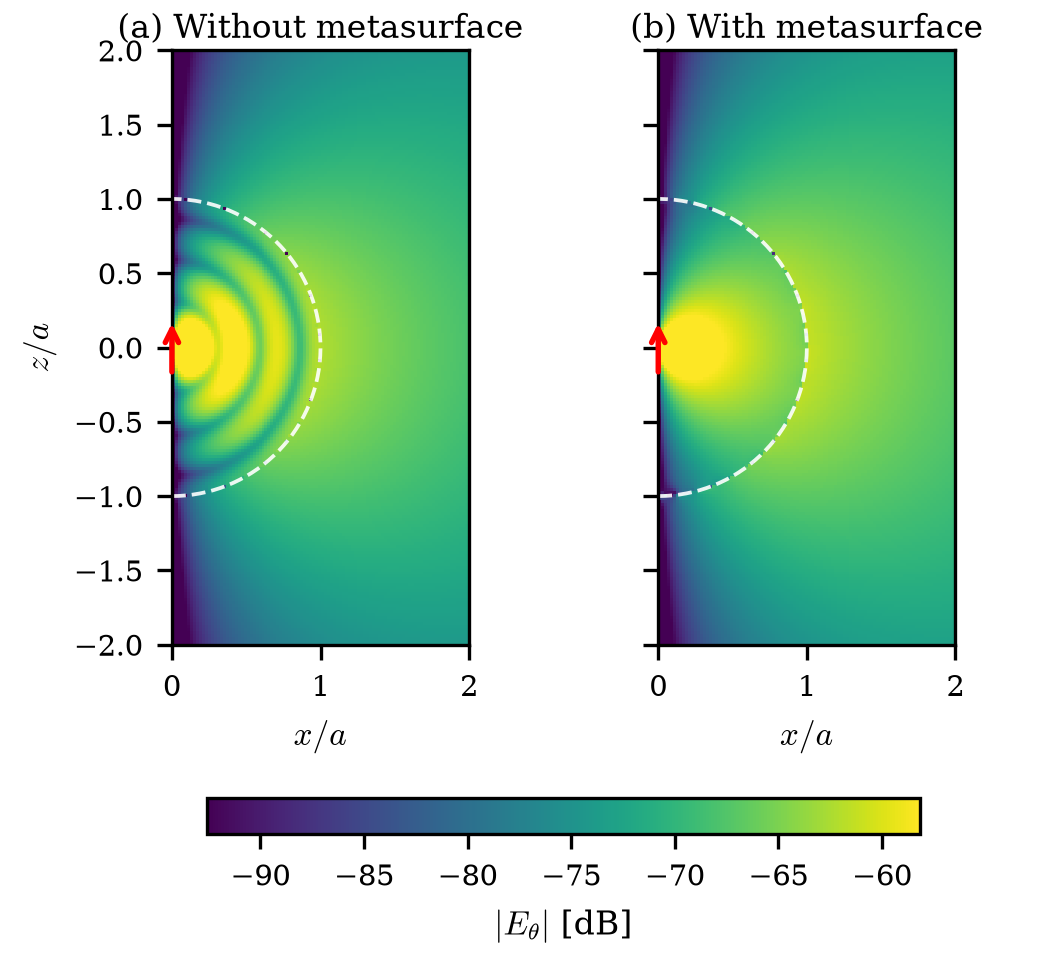}
  \caption{Electric-field magnitude $|E_\theta|$ in the $zx$-plane
  for the 10-GHz dipole-matching example: (a) bare dielectric sphere;
  (b) sphere with the synthesized reciprocal lossless omega-type
  metasurface. Dashed curves mark the sphere boundary, and red arrows
  indicate the centered $z$-directed electric dipole.}
  \label{fig:omega_baseline_fields}
\end{figure}

Figure~\ref{fig:omega_baseline_fields} compares the $zx$-plane
electric-field magnitude $|E_\theta|$ with and without the synthesized
metasurface. Only the half-plane $x\geq0$
is shown by symmetry.

\begin{figure}[t]
  \centering
  \includegraphics[width=\columnwidth]{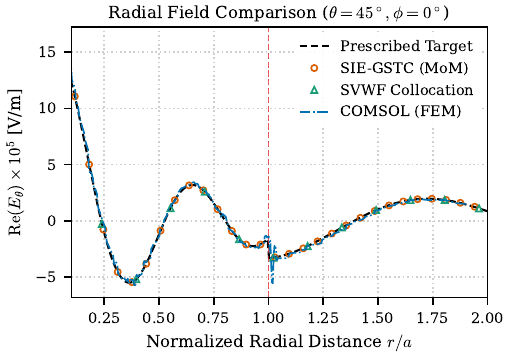}
  \caption{Real part of $E_\theta$ along $\theta=45^\circ$,
  $\phi=0^\circ$, for the synthesized omega-type metasurface.
  The sheet is located at $r/a=1$.}
  \label{fig:omega_radial_comparison}
\end{figure}

For a quantitative comparison, Fig.~\ref{fig:omega_radial_comparison}
shows $\operatorname{Re}(E_\theta)$ along $\theta=45^\circ$,
$\phi=0^\circ$. The SIE-GSTC result is compared with the stipulated
analytical field, the SVWF collocation solution,
and COMSOL finite-element results obtained with the thin-layer model
in Appendix~\ref{app:fem_formulation}. The fields in this comparison are
scaled to an electric current moment of $I\Delta z=1$~A\,m.

\subsection{Dipole Polarization Rotation}
\label{sec:dipole_polarization_rotation}

The preceding example used a three-parameter omega model for a
single prescribed transformation. We now retain the ten independent
parameters of the reciprocal lossless model and examine how the
prescribed transformations determine the extracted tensor structure.
We first synthesize an electric-to-magnetic dipole transformation,
then consider the additional constraints introduced by a complementary
transformation on the same sheet.

\subsubsection{Part A: Single-transformation synthesis}

The sphere, media, and operating frequency are the same as in
Section~\ref{sec:omega_matching_example}. The stipulated interior
field remains that of the centered, $z$-directed electric dipole,
while the exterior target is now the radiation of a centered,
$z$-directed magnetic dipole. Table~\ref{tab:rotation_part_a_transformation}
summarizes this transformation. The magnetic-dipole fields use the
duality normalization
$(\mathbf E_m,\mathbf H_m)=(-\eta\mathbf H_e,\mathbf E_e/\eta)$
for the same effective-moment vector. With this convention, the
relative exterior moment $7^{5/4}$ again conserves normal power
pointwise on the sphere. The forward SIE-GSTC simulation uses the
same interior electric dipole as its excitation. Because the
stipulated total interior field is the unperturbed dipole field,
the intended response is reflectionless. Furthermore, the transformation entails an orthogonal polarization conversion ($E_\theta \to E_\phi$).  

\begin{table}[!ht]
  \caption{Transformation 1: stipulated interior and exterior dipole
  fields. Effective moments are relative to the interior magnitude.}
  \label{tab:rotation_part_a_transformation}
  \centering
  \begin{tabular}{lcc}
    \hline
    Quantity & Interior ($r<a$) & Exterior ($r>a$)\\
    \hline
    Dipole type & Electric & Magnetic\\
    Relative effective moment & $\hat{\mathbf z}$ & $7^{5/4}\hat{\mathbf z}$\\
    Nonzero tangential $E$ & $E_\theta$ & $E_\phi$\\
    Nonzero tangential $H$ & $H_\phi$ & $H_\theta$\\
    \hline
  \end{tabular}
\end{table}

The exterior electric field is azimuthally polarized. The sheet
therefore combines reflectionless matching with conversion between
the two tangential polarization channels.

Table~\ref{tab:rotation_part_a_parameters} gives the synthesized
surface tensors in the local $(\theta,\phi)$ basis. Their components
are uniform over the sphere, consistent with the common
$\sin\theta$ dependence of the prescribed tangential fields.
The dominant coupling satisfies
$\chi_{\theta\phi}\simeq\chi_{\phi\theta}\simeq-2$; its symmetric
traceless part corresponds to pseudochiral
coupling~\cite{asadchy2018bianisotropic}.
Its principal directions
are rotated by approximately $45^\circ$ relative to
$(\hat{\boldsymbol\theta},\hat{\boldsymbol\phi})$ and have coupling
eigenvalues of opposite signs. Smaller isotropic and antisymmetric
contributions remain in the extracted coupling tensor.
For this single transformation, the real synthesis system has rank
seven, so the listed tensors represent the minimum-norm solution
selected by the least-squares extraction. They do not establish a
unique tensor structure for the prescribed transformation.

\begin{table}[!ht]
  \caption{Synthesized surface tensors for Transformation 1 in the
  local $(\theta,\phi)$ basis. Values are rounded.}
  \label{tab:rotation_part_a_parameters}
  \centering
  \renewcommand{\arraystretch}{1.5}
  \begin{tabular}{lc}
    \hline
    Tensor & Synthesized value\\
    \hline
    $\mathbf Y$ (S) &
    $j\begin{bmatrix}
      0.026527&0.023160\\0.023160&0.009576
    \end{bmatrix}$\\[2pt]
    $\mathbf Z$ ($\Omega$) &
    $-j\begin{bmatrix}
      0.004788&0.023161\\0.023161&0.013265
    \end{bmatrix}$\\[2pt]
    $\boldsymbol\chi$ &
    $\begin{bmatrix}
      1.8134\times10^{-4}&-1.999778\\
      -1.999854&1.3226\times10^{-4}
    \end{bmatrix}$\\[2pt]
    $\boldsymbol\gamma$ & $-\boldsymbol\chi^T$\\
    \hline
  \end{tabular}
\end{table}

\begin{figure}[t]
  \centering
  \includegraphics[width=\columnwidth]{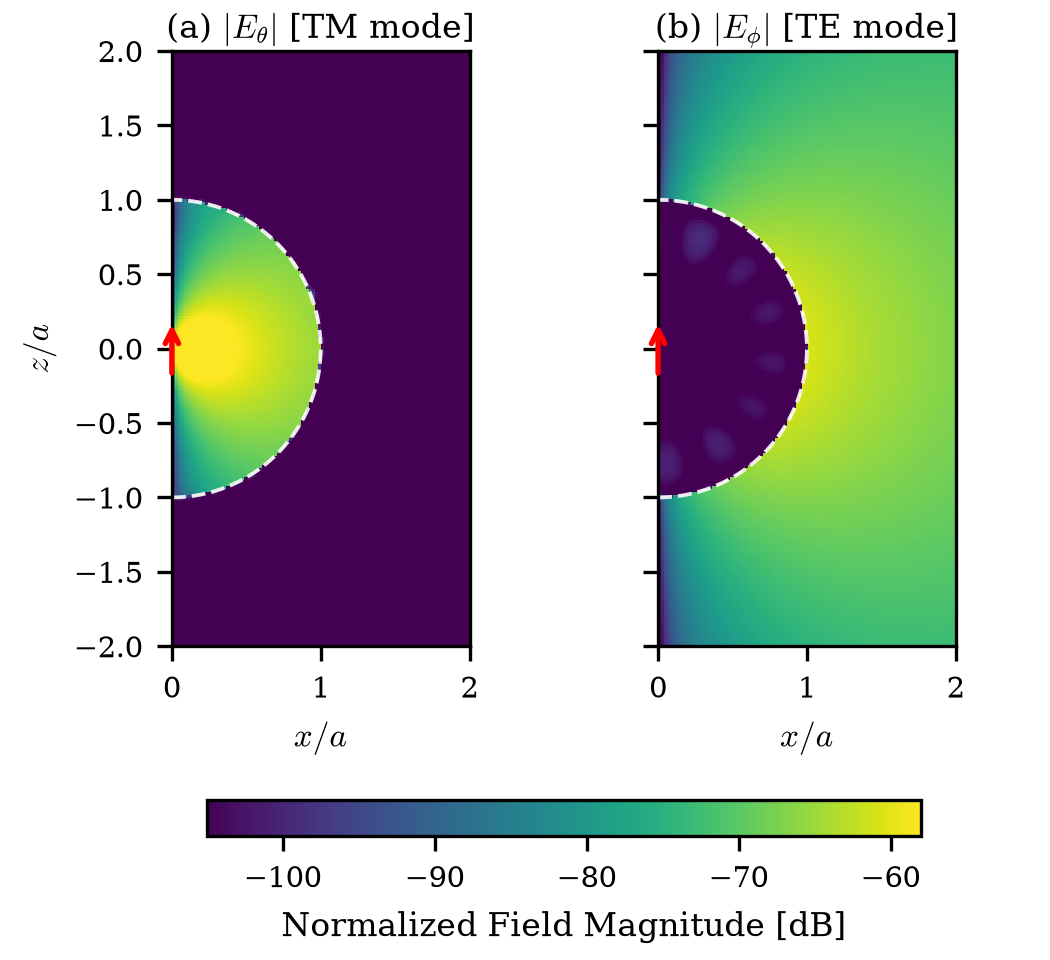}
  \caption{SIE-GSTC electric-field components for Transformation 1.
  Both panels are normalized to the peak sampled $|E_\theta|$
  in the $zx$-plane.}
  \label{fig:rotation_part_a_fields}
\end{figure}

\begin{figure}[t]
  \centering
  \includegraphics[width=\columnwidth]{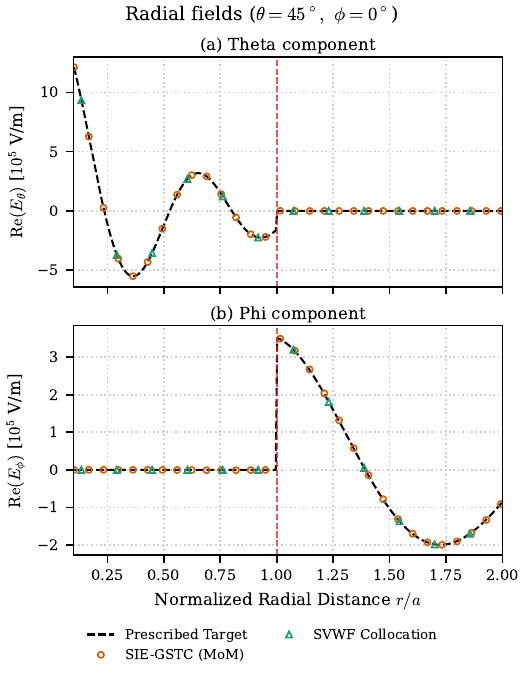}
  \caption{Radial comparison for Transformation 1 at
  $\theta=45^\circ$, $\phi=0^\circ$:
  (a) $\operatorname{Re}(E_\theta)$;
  (b) $\operatorname{Re}(E_\phi)$.
  The vertical dashed line at $r/a=1$ marks the metasurface.}
  \label{fig:rotation_part_a_radial}
\end{figure}

The SIE-GSTC simulation uses 3,796 triangular faces and 5,694 edges,
giving 22,776 unknowns. Figure~\ref{fig:rotation_part_a_fields}
shows the conversion from the interior $E_\theta$ field to exterior
$E_\phi$ radiation. Figure~\ref{fig:rotation_part_a_radial}
compares the dominant component in each region with the stipulated
field and the SVWF solution, using the same current-moment
normalization as Fig.~\ref{fig:omega_radial_comparison}.

\subsubsection{Part B: Two-transformation synthesis}
\label{sec:rotation_part_b}

We now add a complementary magnetic-to-electric dipole transformation
while retaining the first prescribed transformation. Both field pairs
are used together to determine one common set of surface tensors,
as summarized in Table~\ref{tab:rotation_part_b_transformations}.
The geometry and discretization remain those of Part A. All listed
effective moments have the same phase, and each transformation
conserves normal power pointwise. In the forward simulations, the
interior electric and magnetic dipoles are excited separately, with
the synthesized tensors held fixed.

\begin{table}[!ht]
  \caption{Jointly stipulated dipole transformations. Each entry
  gives the dipole type and relative effective-moment vector.}
  \label{tab:rotation_part_b_transformations}
  \centering
  \begin{tabular}{ccc}
    \hline
    Transformation & Interior ($r<a$) & Exterior ($r>a$)\\
    \hline
    1 & Electric, $\hat{\mathbf z}$ & Magnetic, $7^{5/4}\hat{\mathbf z}$\\
    2 & Magnetic, $\hat{\mathbf z}$ & Electric, $7^{5/4}\hat{\mathbf z}$\\
    \hline
  \end{tabular}
\end{table}

For this pair of transformations, the stacked real synthesis system
has rank ten at every mesh face, compared with rank seven in Part A.
Thus, the two field pairs uniquely determine the ten independent
parameters within the reciprocal lossless model. The resulting
tensors are given in Table~\ref{tab:rotation_part_b_parameters};
their components remain uniform in the local $(\theta,\phi)$ basis.
The coupling now has substantial symmetric and antisymmetric
contributions, together with anisotropic electric and magnetic
self-responses. Adding the second transformation therefore changes
the common tensor structure even though the first target field pair
is unchanged.

\begin{table}[!ht]
  \caption{Surface tensors synthesized jointly for Transformations
  1 and 2 in the local $(\theta,\phi)$ basis. Values are rounded.}
  \label{tab:rotation_part_b_parameters}
  \centering
  \renewcommand{\arraystretch}{1.5}
  \begin{tabular}{lc}
    \hline
    Tensor & Synthesized value\\
    \hline
    $\mathbf Y$ (S) &
    $j\begin{bmatrix}
      0.012346&0.015453\\0.015453&0.011503
    \end{bmatrix}$\\[2pt]
    $\mathbf Z$ ($\Omega$) &
    $j\begin{bmatrix}
      646.1027&-828.9459\\-828.9459&632.5053
    \end{bmatrix}$\\[2pt]
    $\boldsymbol\chi$ &
    $\begin{bmatrix}
      1.756709&-1.395123\\1.252997&-1.677783
    \end{bmatrix}$\\[2pt]
    $\boldsymbol\gamma$ & $-\boldsymbol\chi^T$\\
    \hline
  \end{tabular}
\end{table}

\begin{figure}[t]
  \centering
  \includegraphics[width=\columnwidth]{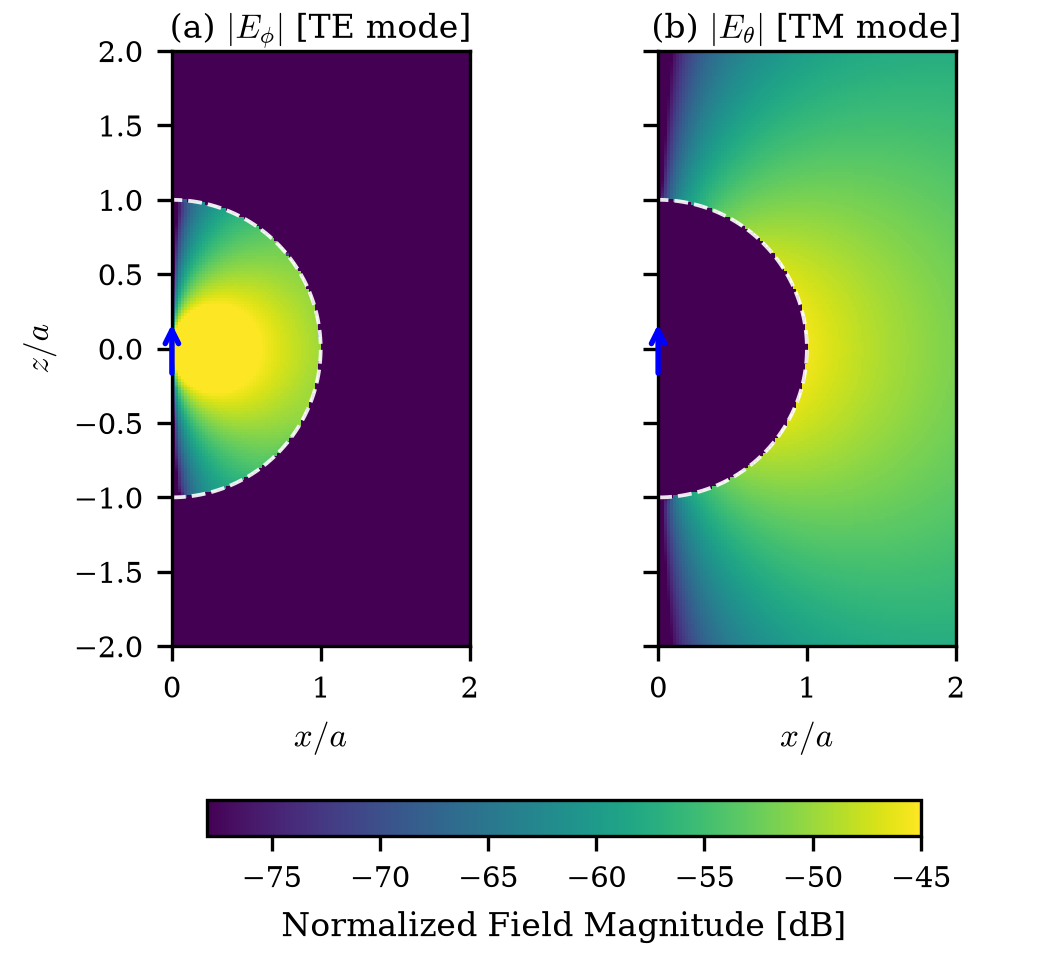}
  \caption{SIE-GSTC electric-field components under magnetic-dipole
  excitation for the jointly synthesized sheet. Both panels are
  normalized to the peak sampled $|E_\phi|$ in the $zx$-plane.}
  \label{fig:rotation_part_b_fields}
\end{figure}

\begin{figure}[t]
  \centering
  \includegraphics[width=\columnwidth]{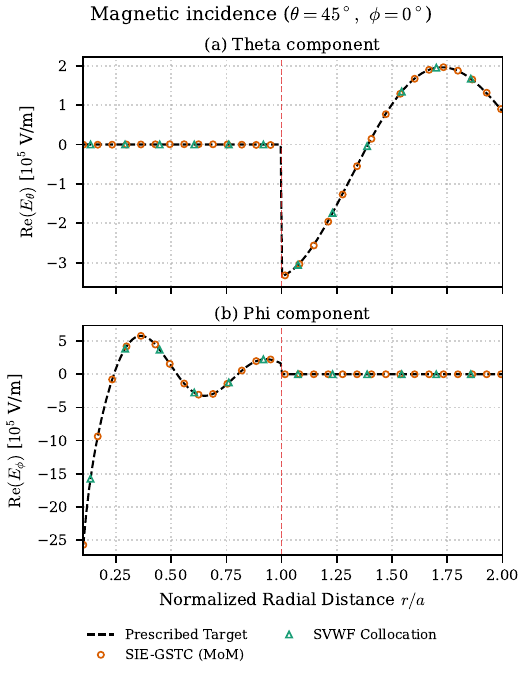}
  \caption{Radial comparison for Transformation 2 at
  $\theta=45^\circ$, $\phi=0^\circ$:
  (a) $\operatorname{Re}(E_\theta)$;
  (b) $\operatorname{Re}(E_\phi)$.
  The vertical dashed line at $r/a=1$ marks the metasurface.}
  \label{fig:rotation_part_b_radial}
\end{figure}

Since the electric-to-magnetic transformation was illustrated in
Part A, we show only the magnetic-incidence results here.
Figure~\ref{fig:rotation_part_b_fields} shows the conversion from
interior $E_\phi$ to exterior $E_\theta$ radiation.
The radial comparison in Fig.~\ref{fig:rotation_part_b_radial}
shows agreement between the SIE-GSTC solution, the stipulated field,
and the SVWF solution, using the same field scaling as in Part A.

\subsection{Circular-Arc Spindle for Dipole Impedance Matching}
\label{sec:circular_arc_spindle}

\begin{figure}[t]
  \centering
  \includegraphics[width=\columnwidth]{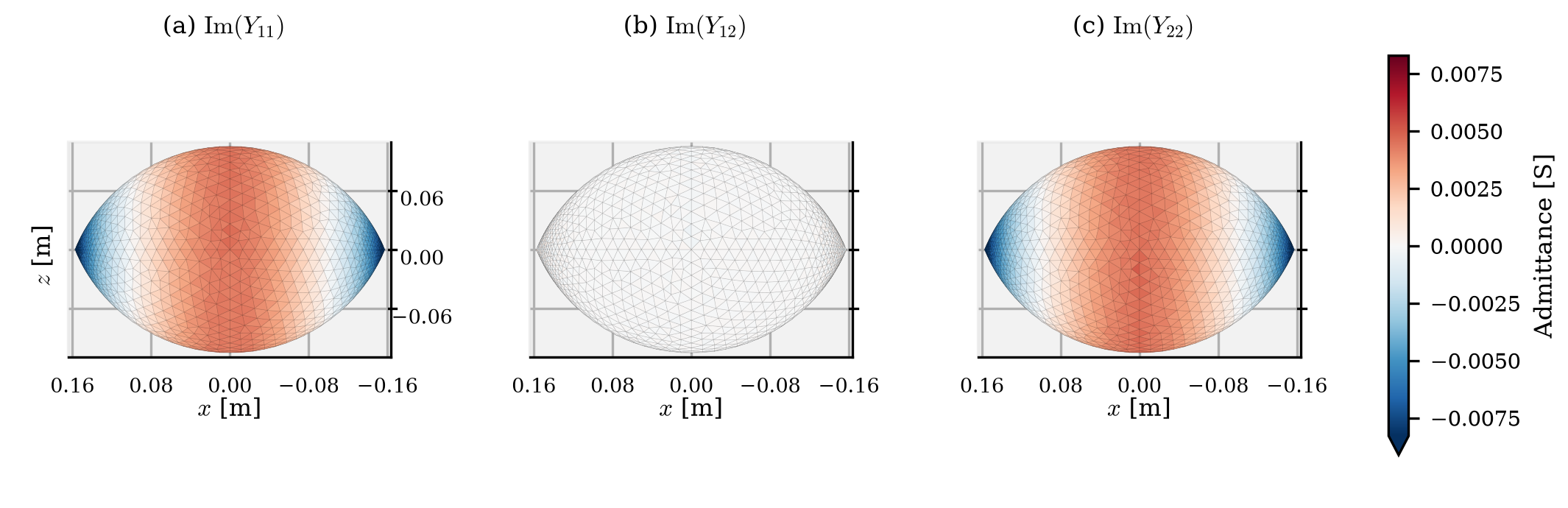}\\[3pt]
  \includegraphics[width=\columnwidth]{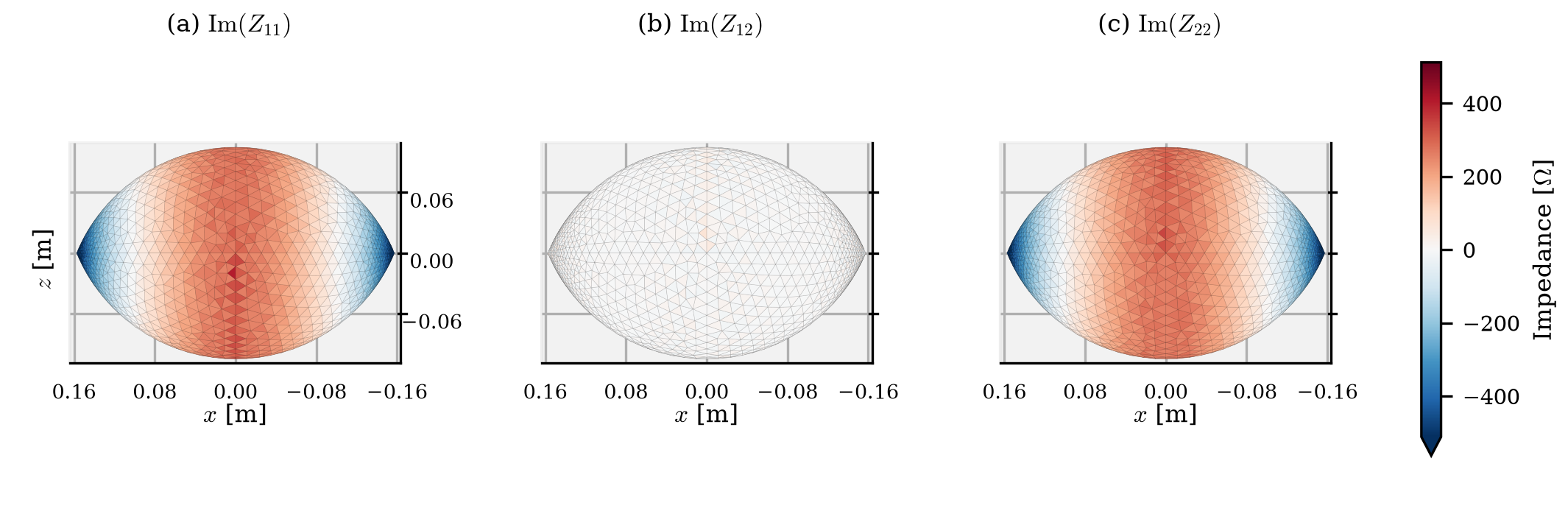}\\[3pt]
  \includegraphics[width=\columnwidth]{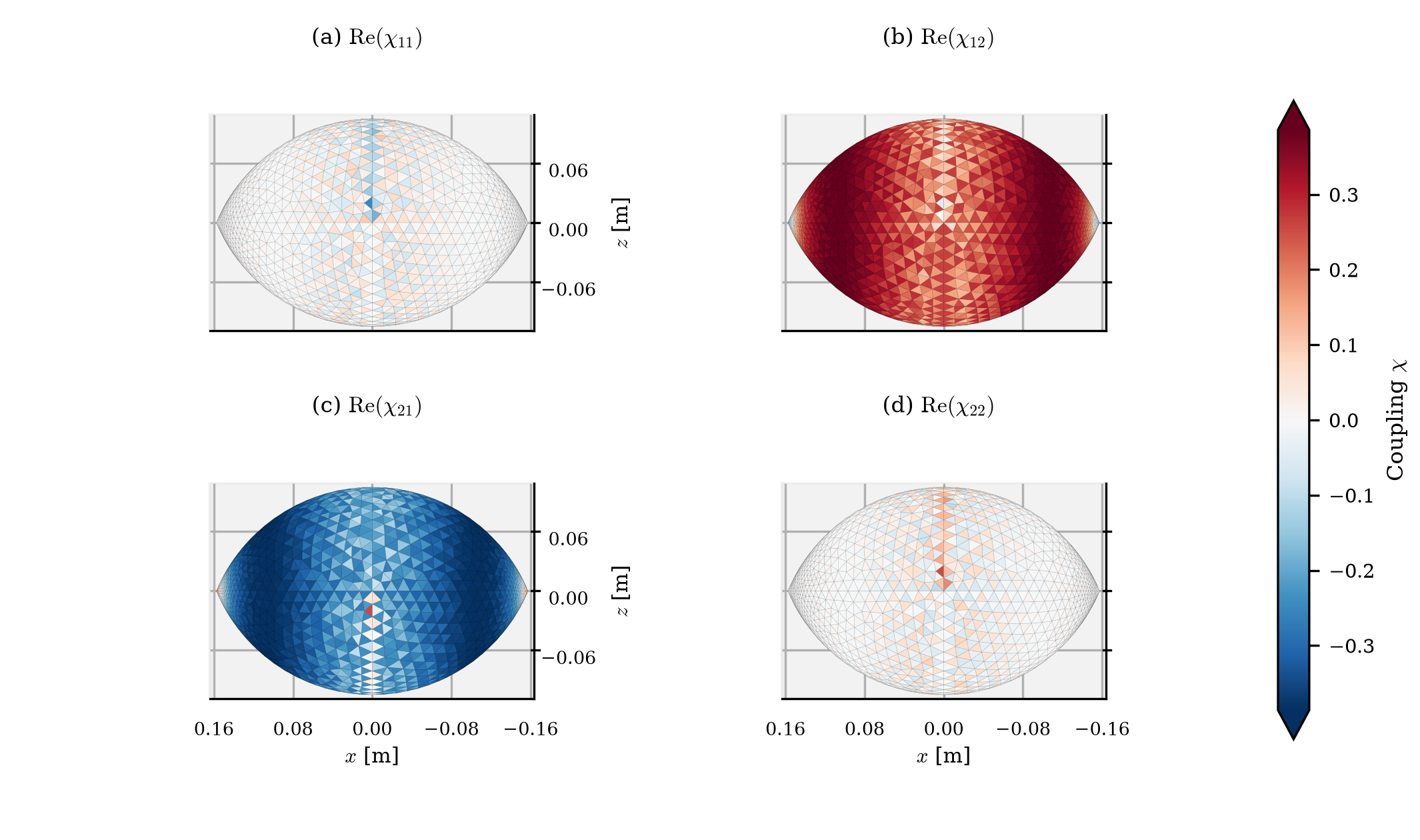}
  \caption{Synthesized reciprocal lossless surface parameter distributions across
  the circular-arc spindle:
  (top) electric admittance block $\operatorname{Im}(Y_{11}, Y_{12}, Y_{22})$ [S];
  (middle) magnetic impedance block $\operatorname{Im}(Z_{11}, Z_{12}, Z_{22})$ [$\Omega$];
  (bottom) magnetoelectric coupling block $\operatorname{Re}(\chi_{11}, \chi_{12}, \chi_{21}, \chi_{22})$.}
  \label{fig:spindle_surface_parameters}
\end{figure}

The spherical examples in Sections~\ref{sec:omega_matching_example}
and~\ref{sec:dipole_polarization_rotation} validated the formulation on
a canonical geometry with constant curvature, where the synthesized
surface tensors remain uniform in the local coordinate basis. To evaluate
the formulation on a nonspherical boundary, this section considers an
axisymmetric circular-arc spindle. On this surface, the synthesized
tensors are spatially inhomogeneous across the mesh. The geometry
also terminates in pointed tips, testing the numerical stability of the
boundary integral discretization near geometric singularities. Because
analytical spherical wave expansions are not applicable to this geometry,
the SIE-GSTC results are compared against a volume finite-element
model implemented in NGSolve~\cite{schoeberl2014ngsolve}, with direct
GSTC interface enforcement as described in Appendix~\ref{app:fem_formulation}.

The spindle is an axisymmetric surface of revolution formed by revolving
a circular arc about the $x$-axis, centered at the origin. It has a maximum
transverse radius of $b = 0.7\lambda_0 \approx 104.9$~mm at $x=0$ and a
total length of $2L = 2.1\lambda_0 \approx 314.8$~mm ($L = 1.05\lambda_0 \approx 157.4$~mm),
with pointed tips at $x = \pm L$. The operating frequency is $f = 2.0$~GHz
($\lambda_0 \approx 149.9$~mm). The interior (Region 1) is a non-magnetic
dielectric with $\varepsilon_{r1} = 5$, and the surrounding medium (Region 2)
is free space ($\varepsilon_{r2} = 1$).

To design an impedance-matched metasurface for two orthogonal linear
polarizations, we jointly stipulate two electric-dipole transformations,
summarized in Table~\ref{tab:spindle_transformations}. In both transformations,
the interior and exterior fields are generated by centered electric dipoles
oriented along $\hat{\mathbf z}$ (Transformation~1) and $\hat{\mathbf y}$
(Transformation~2). The exterior effective moment is scaled by
$\varepsilon_{r1}^{5/4} = 5^{5/4} \approx 7.477$ relative to the interior
moment to conserve normal time-average power. The surface tensors are
synthesized jointly using the ten-parameter reciprocal lossless model.
In the analysis, the interior $z$- and $y$-directed dipoles are
excited separately, with the synthesized surface tensors held fixed.

\begin{table}[!ht]
  \caption{Jointly stipulated dipole transformations for the circular-arc spindle.}
  \label{tab:spindle_transformations}
  \centering
  \begin{tabular}{ccc}
    \hline
    Transformation & Interior ($r \in \text{Region 1}$) & Exterior ($r \in \text{Region 2}$)\\
    \hline
    1 & Electric, $\hat{\mathbf z}$ & Electric, $5^{5/4}\hat{\mathbf z}$\\
    2 & Electric, $\hat{\mathbf y}$ & Electric, $5^{5/4}\hat{\mathbf y}$\\
    \hline
  \end{tabular}
\end{table}

The spindle surface is discretized using a mesh with 1,885 vertices,
3,766 triangular faces, and 5,649 edges, giving 22,596 unknowns.
To resolve the geometric profile near the pointed ends, the mesh
incorporates local refinement toward $x = \pm L$. As in the spherical
examples, the bare dielectric spindle is simulated using the PMCHWT
formulation on the same mesh.

Figure~\ref{fig:spindle_surface_parameters} displays the complete set of ten
independent surface parameters synthesized over the circular-arc spindle.
Because the metasurface is reciprocal and lossless at the synthesis frequency,
the electric admittance $\mathbf Y = j\mathbf B$ and magnetic impedance
$\mathbf Z = j\mathbf X$ are purely imaginary and symmetric, while the
magnetoelectric coupling $\boldsymbol\chi$ is purely real with
$\boldsymbol\gamma = -\boldsymbol\chi^T$. All ten independent parameters
vary from face to face.

\begin{figure}[t]
  \centering
  \includegraphics[width=\columnwidth]{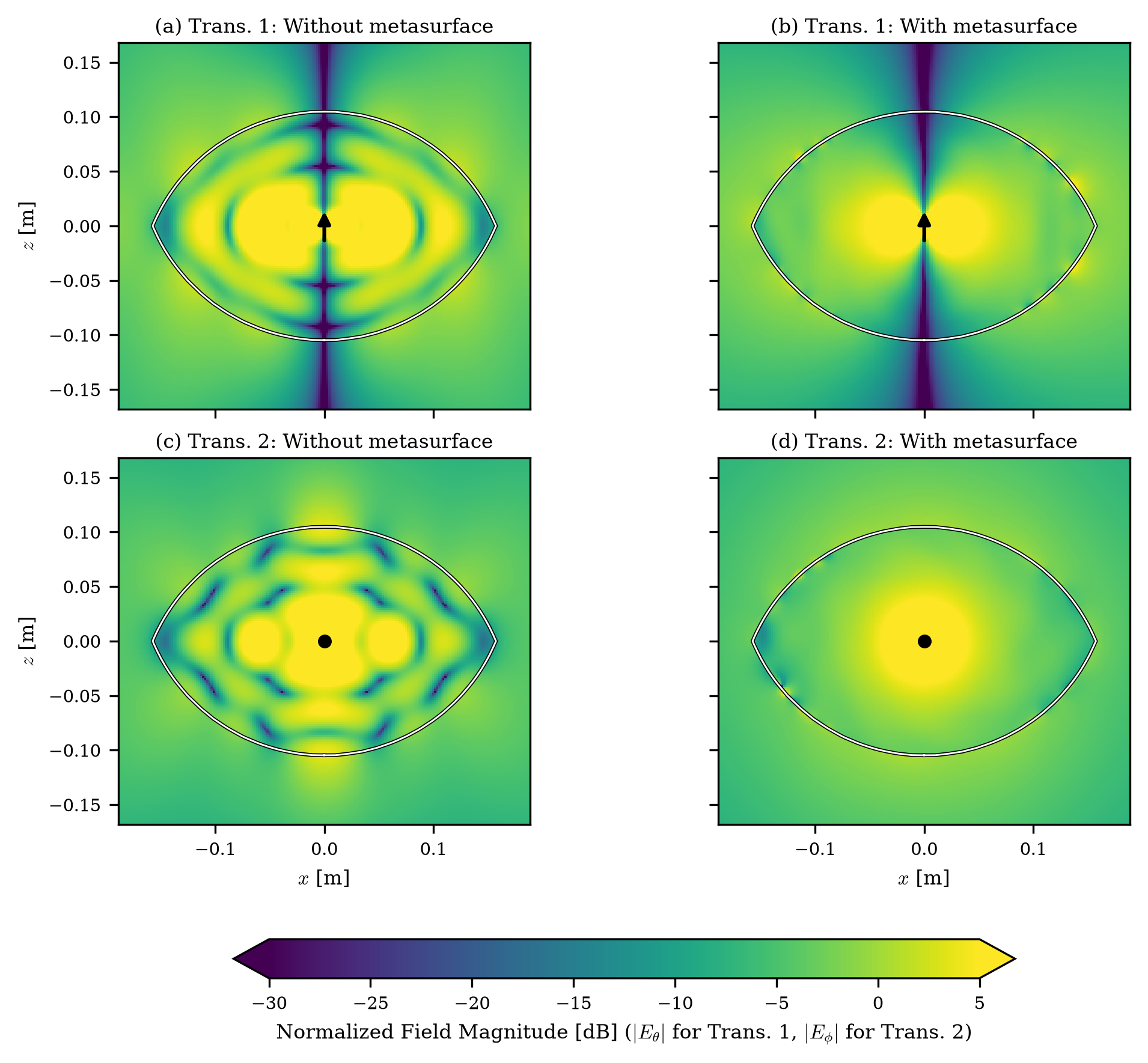}
  \caption{Electric-field magnitudes in the $zx$-plane for the circular-arc spindle,
  comparing the bare dielectric body (PMCHWT) with the synthesized metasurface (SIE-GSTC):
  (a) Transformation~1 ($z$-directed dipole), $|E_\theta|$ without metasurface;
  (b) Transformation~1, $|E_\theta|$ with metasurface;
  (c) Transformation~2 ($y$-directed dipole), $|E_\phi|$ without metasurface;
  (d) Transformation~2, $|E_\phi|$ with metasurface.
  Dashed curves mark the spindle boundary.}
  \label{fig:spindle_combined_2d_maps}
\end{figure}

Figure~\ref{fig:spindle_combined_2d_maps} compares the $zx$-plane electric-field
magnitude distributions without and with the synthesized metasurface for both
transformations. For Transformation~1 ($z$-directed dipole), the bare dielectric
spindle in Fig.~\ref{fig:spindle_combined_2d_maps}(a) produces internal reflections
that distort the field inside the core, together with a perturbed exterior
radiation pattern. With the synthesized metasurface in Fig.~\ref{fig:spindle_combined_2d_maps}(b),
the internal reflections are suppressed, and the exterior field establishes the
stipulated dipole pattern. For Transformation~2 ($y$-directed dipole), the bare
spindle exhibits pronounced standing-wave distortion in Fig.~\ref{fig:spindle_combined_2d_maps}(c),
whereas the metasurface in Fig.~\ref{fig:spindle_combined_2d_maps}(d) preserves the
interior dipole field and produces the matched exterior radiation. Together, these
panels confirm that the single set of synthesized surface tensors simultaneously
matches both orthogonal linear polarizations on the nonspherical interface.

\begin{figure}[t]
  \centering
  \includegraphics[width=\columnwidth]{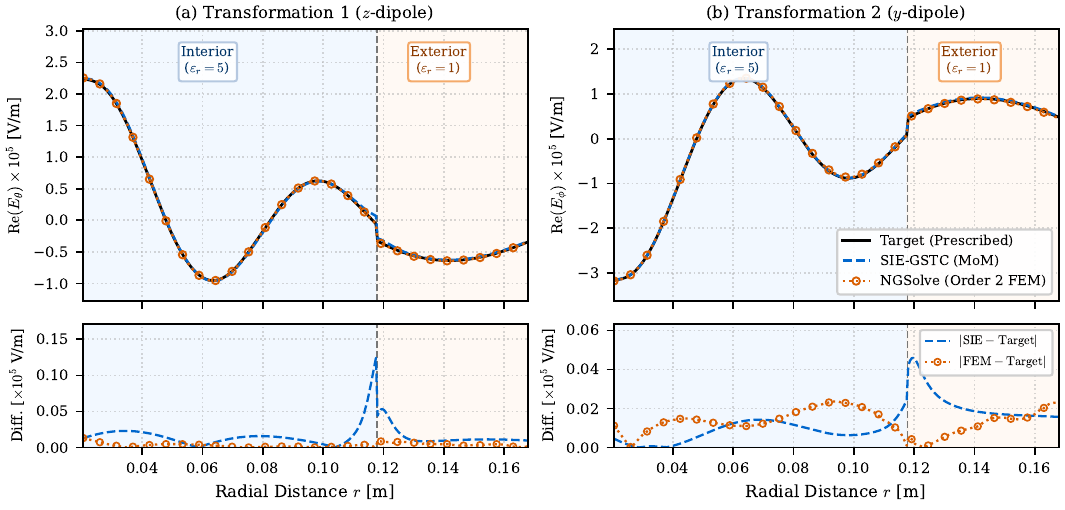}
  \caption{Radial comparison along $\theta=45^\circ$, $\phi=0^\circ$ for the circular-arc spindle,
  comparing the stipulated target field, the proposed SIE-GSTC solution, and the NGSolve
  volume FEM solution with direct GSTC interface enforcement:
  (a) Transformation~1 ($z$-directed dipole), plotting $\operatorname{Re}(E_\theta)$;
  (b) Transformation~2 ($y$-directed dipole), plotting $\operatorname{Re}(E_\phi)$.
  The vertical dashed line at $r \approx 0.118$~m marks the spindle boundary.
  Bottom subpanels show the absolute difference relative to the stipulated target.}
  \label{fig:spindle_radial_cut}
\end{figure}

For a quantitative evaluation, Fig.~\ref{fig:spindle_radial_cut} compares
the radial field profiles along $\theta=45^\circ$, $\phi=0^\circ$, where the
spindle interface is located at $r \approx 0.118$~m. Because separation of
variables is not applicable to this nonspherical geometry, the SIE-GSTC
results are compared against both the stipulated analytical fields and
an independent NGSolve solution using second-order curl-conforming
elements on a tetrahedral volume mesh. The FEM and SIE models share
the same planar interface triangles and surface tensors.
Figure~\ref{fig:spindle_radial_cut}(a)
plots $\operatorname{Re}(E_\theta)$ for Transformation~1 ($z$-directed dipole),
and Fig.~\ref{fig:spindle_radial_cut}(b) plots $\operatorname{Re}(E_\phi)$ for
Transformation~2 ($y$-directed dipole). In both cases, the SIE-GSTC solution
agrees closely with the target field and the finite-element benchmark throughout
both the interior dielectric core ($r < 0.118$~m) and the exterior free-space
region ($r > 0.118$~m) along this observation line. The difference
subpanels show the absolute deviations of both numerical solutions
from the stipulated target. These comparisons provide an additional
check of the SIE-GSTC solution for spatially varying bianisotropic
tensors on a nonspherical interface.

\section{Conclusion}
\label{sec:conclusion}
Separating the local GSTC coupling from the regional integral
operators allows closed bianisotropic metasurfaces to be analyzed
using standard SIE assembly routines. Recasting the same GSTC
relations as a least-squares problem connects prescribed fields with
the surface tensors used in the forward solution. We emphasize
reciprocal passive lossless synthesis, enforcing these properties
directly through the surface-parameter model at the synthesis
frequency. For such designs,
local conservation of normal power is necessary, and several
prescribed transformations must also be compatible with a common
tensor set.

The spherical examples demonstrate impedance matching and
polarization conversion with passive lossless sheets. In the
polarization-conversion example, the tensors extracted from a single
transformation represent one admissible solution; their structure
does not establish a unique constitutive requirement for the
prescribed fields. Adding the
complementary transformation determines a unique tensor set within
the reciprocal lossless model for the illustrated case. The third
example uses a circular-arc spindle to assess the formulation on a
nonspherical geometry with spatially varying surface tensors. The
computed fields agree closely with the stipulated fields and an
independent FEM solution along the reported radial cut.

The present treatment assumes tangential surface polarizations and
an invertible local GSTC map. Extending the formulation to include
normal polarizations remains a direction for further work.

\section*{Acknowledgment}

The first author used OpenAI Codex and Antigravity
to assist with implementation of the publicly released
source code accompanying this paper, particularly the C++/CUDA solver
and NGSolve validation workflows described in
Sections~\ref{sec:mom_discretization} and~\ref{sec:numerical_validation}
and Appendix~\ref{app:fem_formulation}. These tools also assisted with
manuscript drafting and revision, including checks of the mathematical
expressions in
Sections~\ref{sec:integral_equation_system}
and~\ref{sec:surface_parameter_synthesis}. The research ideas and
formulation choices were developed by the authors. The tools
supported implementation and presentation under the first author's
direction and review. The authors take responsibility for the
software and final manuscript.

\appendix[Finite-Element Validation Models]
\label{app:fem_formulation}

Two finite-element models provide additional comparisons for the
SIE-GSTC solutions. The spherical impedance-matching example uses
a thin material layer implemented in COMSOL, whereas the spindle
example uses a zero-thickness GSTC interface implemented in NGSolve.
These comparisons complement the spherical-wave reference model
described in Section~\ref{sec:numerical_validation}.

\subsection{Equivalent Thin Layer in COMSOL}

For the comparison in Section~\ref{sec:omega_matching_example}, the
sheet is replaced by a shell $\Omega_s$ of thickness $\tau$.
Distributing the surface polarization currents through this thickness
gives the bianisotropic volume constitutive
law~\cite{yastenko2003planewave,Oijala2016current}
\begin{equation}
  \label{eq:fem_thin_layer_constitutive}
  \begin{bmatrix}\mathbf D\\\mathbf B\end{bmatrix}
  =\left[
    \begin{bmatrix}\varepsilon_0\mathbf I&\mathbf0\\
      \mathbf0&\mu_0\mathbf I\end{bmatrix}
    +\frac{1}{j\omega\tau}
    \begin{bmatrix}
      \mathbf Y & \boldsymbol\chi\\
      \boldsymbol\gamma & \mathbf Z
    \end{bmatrix}
  \right]
  \begin{bmatrix}\mathbf E\\\mathbf H\end{bmatrix}.
\end{equation}
Here, $\mathrm{cart}$ denotes the $3\times3$ embedding of each
tangential surface tensor, with zero normal response. This thin-layer
approximation identifies the fields driving the volume polarizations
with the average fields of the sheet and requires an electrically
thin shell. The magnetoelectric terms are included through modified
constitutive variables in COMSOL's Equation View. The reported
comparison uses $\tau=0.01\lambda_0$, five swept prism layers through
the thickness, and a tangential maximum element size of
$\lambda_0/90$.

\subsection{Direct GSTC Interface in NGSolve}

Let $\Omega_1$ and $\Omega_2$ denote the interior and truncated
exterior computational regions. The NGSolve
model~\cite{schoeberl2014ngsolve} uses separate regional
curl-conforming finite-element spaces on $\Omega_1$ and $\Omega_2$,
allowing independent tangential electric traces across $S$. For the interior dipole excitations considered here,
write $\mathbf E_1=\mathbf E_1^{\mathrm{inc}}+\mathbf u_1$ and
$\mathbf E_2=\mathbf u_2$. The FEM unknowns are the regular interior
correction $\mathbf u_1$ and the exterior total field $\mathbf u_2$.

To eliminate the magnetic traces in favor of the electric unknowns,
assume that the local sheet-impedance tensor $\mathbf Z$ is nonsingular,
and write $\Delta\mathbf E_{\tan}=\mathbf E_{2,\tan}-\mathbf E_{1,\tan}$
and $\Delta\mathbf H_{\tan}=\mathbf H_{2,\tan}-\mathbf H_{1,\tan}$.
Solving the $\mathbf M_S$ relation in
\eqref{eq:GSTC_currents_avg_fields}--\eqref{eq:sheet_current_jumps} for
$\mathbf H_{\mathrm{avg},\tan}$, substituting into the $\mathbf J_S$
relation, and applying
$\hat{\mathbf n}\times(\hat{\mathbf n}\times\mathbf v)=-\mathbf v$ gives
\begin{equation}
  \label{eq:fem_gstc_elimination}
  \begin{aligned}
    \mathbf H_{\mathrm{avg},\tan}
      &=-\mathbf Z^{-1}\!\left(\hat{\mathbf n}\times\Delta\mathbf E_{\tan}
      +\boldsymbol\gamma\mathbf E_{\mathrm{avg},\tan}\right),\\
    \Delta\mathbf H_{\tan}
      &=-\hat{\mathbf n}\times\!\left(\mathbf Y\mathbf E_{\mathrm{avg},\tan}
      +\boldsymbol\chi\mathbf H_{\mathrm{avg},\tan}\right).
  \end{aligned}
\end{equation}
Since $\mathbf H_{1,2,\tan}=\mathbf H_{\mathrm{avg},\tan}\mp\tfrac12\Delta\mathbf H_{\tan}$,
these relations assemble the local $4\times4$ admittance map $\mathsf B$
relating the total tangential fields:
\begin{equation}
  \label{eq:fem_interface_map}
  \begin{bmatrix}\mathbf H_{1,\tan}\\\mathbf H_{2,\tan}\end{bmatrix}
  =\mathsf B
    \begin{bmatrix}\mathbf E_{1,\tan}\\\mathbf E_{2,\tan}\end{bmatrix}.
\end{equation}
Writing $\mathbf H_1=\mathbf H_1^{\mathrm{inc}}+\mathbf H_1^{\mathrm{scat}}$
with $\mathbf H_1^{\mathrm{scat}}=j/(\omega\mu_1)\nabla\times\mathbf u_1$
and substituting $\mathbf E_{1,\tan}=\mathbf E_{1,\tan}^{\mathrm{inc}}+\mathbf u_{1,\tan}$,
$\mathbf E_{2,\tan}=\mathbf u_{2,\tan}$ into \eqref{eq:fem_interface_map}
separates the magnetic traces of the FEM unknowns into a linear
operator $\mathbf h_i[\mathbf u]$ and a known source vector $\mathbf g_i$:
\begin{equation}
  \label{eq:fem_source_split}
  \begin{aligned}
    \begin{bmatrix}\mathbf H_{1,\tan}^{\mathrm{scat}}\\\mathbf H_{2,\tan}\end{bmatrix}
    &=\begin{bmatrix}\mathbf h_1[\mathbf u]\\\mathbf h_2[\mathbf u]\end{bmatrix}
    +\begin{bmatrix}\mathbf g_1\\\mathbf g_2\end{bmatrix},
    \qquad
    \begin{bmatrix}\mathbf h_1[\mathbf u]\\\mathbf h_2[\mathbf u]\end{bmatrix}
    =\mathsf B
      \begin{bmatrix}\mathbf u_{1,\tan}\\\mathbf u_{2,\tan}\end{bmatrix},\\
    \begin{bmatrix}\mathbf g_1\\\mathbf g_2\end{bmatrix}
    &=\mathsf B
      \begin{bmatrix}\mathbf E_{1,\tan}^{\mathrm{inc}}\\\mathbf0\end{bmatrix}
      -\begin{bmatrix}\mathbf H_{1,\tan}^{\mathrm{inc}}\\\mathbf0\end{bmatrix}.
  \end{aligned}
\end{equation}
Both GSTCs are therefore incorporated without introducing independent
magnetic-field unknowns. Because $\Omega_1$ and $\Omega_2$ have outward
normals $\hat{\mathbf n}$ and $-\hat{\mathbf n}$ on $S$, testing the
regional curl--curl equations with $\mathbf v_i$ and integrating by parts
gives the weak form: find $\mathbf u=(\mathbf u_1,\mathbf u_2)$ such that
\begingroup
\small
\begin{equation}
  \label{eq:fem_weak_form}
  \begin{aligned}
    &\sum_{i=1}^{2}\int_{\Omega_i}
      \left[\frac{(\nabla\times\mathbf u_i)\cdot
      (\nabla\times\mathbf v_i)}{\mu_i}
      -\omega^2\varepsilon_i\mathbf u_i\cdot\mathbf v_i\right]
      \,\mathrm dV\\
    &\quad-j\omega\int_S
      \left[(\hat{\mathbf n}\times\mathbf h_1[\mathbf u])\cdot\mathbf v_{1,\tan}
      -(\hat{\mathbf n}\times\mathbf h_2[\mathbf u])\cdot\mathbf v_{2,\tan}\right]
      \,\mathrm dS\\
    &=j\omega\int_S
      \left[(\hat{\mathbf n}\times\mathbf g_1)\cdot\mathbf v_{1,\tan}
      -(\hat{\mathbf n}\times\mathbf g_2)\cdot\mathbf v_{2,\tan}\right]
      \,\mathrm dS
  \end{aligned}
\end{equation}
\endgroup
for every admissible test pair. The exterior volume integrals include
a radial perfectly matched layer (PML) through complex coordinate
stretching; the tangential test fields vanish at its outer boundary.

The spindle comparison uses NGSolve version 6.2.2608 with second-order
curl-conforming elements on 45,135 tetrahedra and 450,573 free degrees
of freedom. The interface retains the original planar SIE triangles,
local frames, and piecewise constant surface tensors. The physical
air region extends to $1.8\lambda_0$ from the origin, followed by a
PML of thickness $0.25\lambda_0$.

\bibliographystyle{IEEEtran}
\bibliography{references}

\begin{thebibliography}{10}
\providecommand{\url}[1]{#1}
\csname url@samestyle\endcsname
\providecommand{\newblock}{\relax}
\providecommand{\bibinfo}[2]{#2}
\providecommand{\BIBentrySTDinterwordspacing}{\spaceskip=0pt\relax}
\providecommand{\BIBentryALTinterwordstretchfactor}{4}
\providecommand{\BIBentryALTinterwordspacing}{\spaceskip=\fontdimen2\font plus
\BIBentryALTinterwordstretchfactor\fontdimen3\font minus
  \fontdimen4\font\relax}
\providecommand{\BIBforeignlanguage}[2]{{%
\expandafter\ifx\csname l@#1\endcsname\relax
\typeout{** WARNING: IEEEtran.bst: No hyphenation pattern has been}%
\typeout{** loaded for the language `#1'. Using the pattern for}%
\typeout{** the default language instead.}%
\else
\language=\csname l@#1\endcsname
\fi
#2}}
\providecommand{\BIBdecl}{\relax}
\BIBdecl

\bibitem{BudhuGrbic+2021+4075+4112}
\BIBentryALTinterwordspacing
J.~Budhu and A.~Grbic, ``Recent advances in bianisotropic boundary conditions:
  theory, capabilities, realizations, and applications,'' \emph{Nanophotonics},
  vol.~10, no.~16, pp. 4075--4112, 2021. [Online]. Available:
  \url{https://doi.org/10.1515/nanoph-2021-0401}
\BIBentrySTDinterwordspacing

\bibitem{PfeifferGrbic2014optimal}
\BIBentryALTinterwordspacing
C.~Pfeiffer and A.~Grbic, ``Bianisotropic metasurfaces for optimal polarization
  control: Analysis and synthesis,'' \emph{Phys. Rev. Appl.}, vol.~2, p.
  044011, Oct 2014. [Online]. Available:
  \url{https://link.aps.org/doi/10.1103/PhysRevApplied.2.044011}
\BIBentrySTDinterwordspacing

\bibitem{photonics8060197}
\BIBentryALTinterwordspacing
L.~Szymanski, B.~O. Raeker, C.-W. Lin, and A.~Grbic, ``Fundamentals of
  lossless, reciprocal bianisotropic metasurface design,'' \emph{Photonics},
  vol.~8, no.~6, p. 197, 2021. [Online]. Available:
  \url{https://www.mdpi.com/2304-6732/8/6/197}
\BIBentrySTDinterwordspacing

\bibitem{asadchy2018bianisotropic}
V.~S. Asadchy, A.~D{\'i}az-Rubio, and S.~A. Tretyakov, ``Bianisotropic
  metasurfaces: physics and applications,'' \emph{Nanophotonics}, vol.~7,
  no.~6, pp. 1069--1094, 2018.

\bibitem{budhu2024aperiodic}
J.~Budhu and A.~Grbic, ``Aperiodic metasurface synthesis techniques and
  designs,'' in \emph{Metamaterials-by-Design: Theory, Technologies, and
  Vision}, A.~Al{\`u}, N.~Engheta, A.~Massa, and G.~Oliveri, Eds.\hskip 1em
  plus 0.5em minus 0.4em\relax Cambridge, MA: Elsevier, 2024, ch.~4, pp.
  75--114.

\bibitem{Smy2022ie_gstc}
T.~J. Smy, V.~Tiukuvaara, and S.~Gupta, ``Ie-gstc metasurface field solver
  using surface susceptibility tensors with normal polarizabilities,''
  \emph{IEEE Transactions on Antennas and Propagation}, vol.~70, no.~6, pp.
  4752--4765, 2022.

\bibitem{kim2025three}
\BIBentryALTinterwordspacing
I.~Kim, Y.~Noh, H.-R. Im, I.-P. Hong, H.~Lee, and J.-G. Yook,
  ``Three-dimensional integral equation-based gstc method for composite
  structure with arbitrary-shaped nonpenetrating metasurface,'' \emph{IET
  Microwaves, Antennas \& Propagation}, vol.~19, no.~1, p. e70012, 2025.
  [Online]. Available:
  \url{https://ietresearch.onlinelibrary.wiley.com/doi/abs/10.1049/mia2.70012}
\BIBentrySTDinterwordspacing

\bibitem{sierra2026sie}
S.~Celis~Sierra, R.~Zhao, R.~Chen, and H.~Bagci, ``A surface integral equation
  solver for simulation of metasurfaces described by monoanisotropic
  generalized sheet transition conditions,'' \emph{IEEE Transactions on
  Antennas and Propagation}, vol.~74, no.~1, pp. 801--816, 2026.

\bibitem{budhu2026sie}
J.~Budhu and D.~L. Dault, ``An {SIE-GSTC} solver for arbitrarily shaped
  biisotropic composite metasurfaces,'' in \emph{2026 IEEE International
  Symposium on Antennas and Propagation and USNC-URSI Radio Science Meeting
  (AP-S/USNC-URSI)}, Detroit, MI, USA, 2026, pp. 318--321.

\bibitem{sierra2026singletrace}
\BIBentryALTinterwordspacing
S.~Celis~Sierra, J.~Shao, R.~Zhao, R.~Chen, P.~Mondal, and H.~Bagci, ``A
  single-trace surface integral equation solver for simulation of open
  bianisotropic metasurfaces described by generalized sheet transition
  conditions,'' arXiv preprint arXiv:2607.20659, Jul. 2026. [Online].
  Available: \url{https://arxiv.org/abs/2607.20659}
\BIBentrySTDinterwordspacing

\bibitem{sierra2026thinsheet}
\BIBentryALTinterwordspacing
S.~Celis~Sierra, M.~Khamitova, R.~Zhao, S.~B. Sayed, and H.~Bagci, ``A thin
  sheet volume integral equation solver for simulation of bianisotropic
  metasurfaces,'' arXiv preprint arXiv:2604.21474, Apr. 2026. [Online].
  Available: \url{https://arxiv.org/abs/2604.21474}
\BIBentrySTDinterwordspacing

\bibitem{farinas2026_sie-gstc}
G.~Farinas~Perez and J.~Budhu, ``Projector surface integral equation
  formulation with generalized sheet transition conditions,'' in \emph{2026
  IEEE International Symposium on Antennas and Propagation and USNC-URSI Radio
  Science Meeting (AP-S/USNC-URSI)}, 2026, pp. 796--799.

\bibitem{jia2019synthesis}
X.~Jia, Y.~Vahabzadeh, C.~Caloz, and F.~Yang, ``Synthesis of spherical
  metasurfaces based on susceptibility tensor {GSTCs},'' \emph{IEEE
  Transactions on Antennas and Propagation}, vol.~67, no.~4, pp. 2542--2554,
  2019.

\bibitem{achouri2021electromagnetic}
K.~Achouri and C.~Caloz, \emph{Electromagnetic Metasurfaces: Theory and
  Applications}.\hskip 1em plus 0.5em minus 0.4em\relax Wiley-IEEE Press, 2021.

\bibitem{farinas2026siegstccode}
\BIBentryALTinterwordspacing
G.~Farinas~Perez, ``{SIE-GSTC} publication code,'' GitHub repository, 2026,
  accessed: Nov. 11, 2026. [Online]. Available:
  \url{https://github.com/sie-mom/sie-gstc-2026}
\BIBentrySTDinterwordspacing

\bibitem{Medgyesi-Mitschang:94}
\BIBentryALTinterwordspacing
L.~N. Medgyesi-Mitschang, J.~M. Putnam, and M.~B. Gedera, ``Generalized method
  of moments for three-dimensional penetrable scatterers,'' \emph{J. Opt. Soc.
  Am. A}, vol.~11, no.~4, pp. 1383--1398, Apr 1994. [Online]. Available:
  \url{https://opg.optica.org/josaa/abstract.cfm?URI=josaa-11-4-1383}
\BIBentrySTDinterwordspacing

\bibitem{gibson2021method}
W.~C. Gibson, \emph{The Method of Moments in Electromagnetics}, 3rd~ed.\hskip
  1em plus 0.5em minus 0.4em\relax Chapman and Hall/CRC, 2022.

\bibitem{rao1982electromagnetic}
S.~Rao, D.~Wilton, and A.~Glisson, ``Electromagnetic scattering by surfaces of
  arbitrary shape,'' \emph{IEEE Transactions on Antennas and Propagation},
  vol.~30, no.~3, pp. 409--418, 1982.

\bibitem{golub2013matrix}
G.~H. Golub and C.~F. Van~Loan, \emph{Matrix Computations}, 4th~ed.\hskip 1em
  plus 0.5em minus 0.4em\relax Johns Hopkins University Press, 2013.

\bibitem{epstein2016arbitrary}
A.~Epstein and G.~V. Eleftheriades, ``Arbitrary power-conserving field
  transformations with passive lossless {Omega}-type bianisotropic
  metasurfaces,'' \emph{IEEE Transactions on Antennas and Propagation},
  vol.~64, no.~9, pp. 3880--3895, Sep. 2016.

\bibitem{Sandeep2019fastSWVF}
S.~Sandeep and S.~Y. Huang, ``Fast analysis of spherical metasurfaces using
  vector wave function expansion,'' \emph{IEEE Antennas and Wireless
  Propagation Letters}, vol.~18, no.~6, pp. 1086--1090, 2019.

\bibitem{jackson1999classical}
J.~Jackson, \emph{Classical Electrodynamics}, 3rd~ed.\hskip 1em plus 0.5em
  minus 0.4em\relax John Wiley \& Sons, 1999.

\bibitem{poggio1973integral}
A.~J. Poggio and E.~K. Miller, ``Integral equation solutions of
  three-dimensional scattering problems,'' in \emph{Computer Techniques for
  Electromagnetics}, R.~Mittra, Ed.\hskip 1em plus 0.5em minus 0.4em\relax
  Pergamon Press, 1973, ch.~4, pp. 159--262.

\bibitem{schoeberl2014ngsolve}
\BIBentryALTinterwordspacing
J.~Sch{\"o}berl, ``{C++11} implementation of finite elements in {NGSolve},''
  Institute for Analysis and Scientific Computing, Vienna University of
  Technology, ASC Report 30/2014, 2014. [Online]. Available:
  \url{https://ngsolve.org/_static/ngs-cpp11.pdf}
\BIBentrySTDinterwordspacing

\bibitem{yastenko2003planewave}
V.~Yatsenko, S.~Maslovski, S.~Tretyakov, S.~Prosvirnin, and S.~Zouhdi,
  ``Plane-wave reflection from double arrays of small magnetoelectric
  scatterers,'' \emph{IEEE Transactions on Antennas and Propagation}, vol.~51,
  no.~1, pp. 2--11, 2003.

\bibitem{Oijala2016current}
P.~Yl{\"a}-Oijala, J.~Markkanen, and S.~J{\"a}rvenp{\"a}{\"a}, ``Current-based
  volume integral equation formulation for bianisotropic materials,''
  \emph{IEEE Transactions on Antennas and Propagation}, vol.~64, no.~8, pp.
  3470--3477, 2016.

\end{thebibliography}

\begin{IEEEbiography}[{\includegraphics[
  width=1in,height=1.25in,
  trim=189.66bp 0bp 189.66bp 0bp,clip,keepaspectratio
]{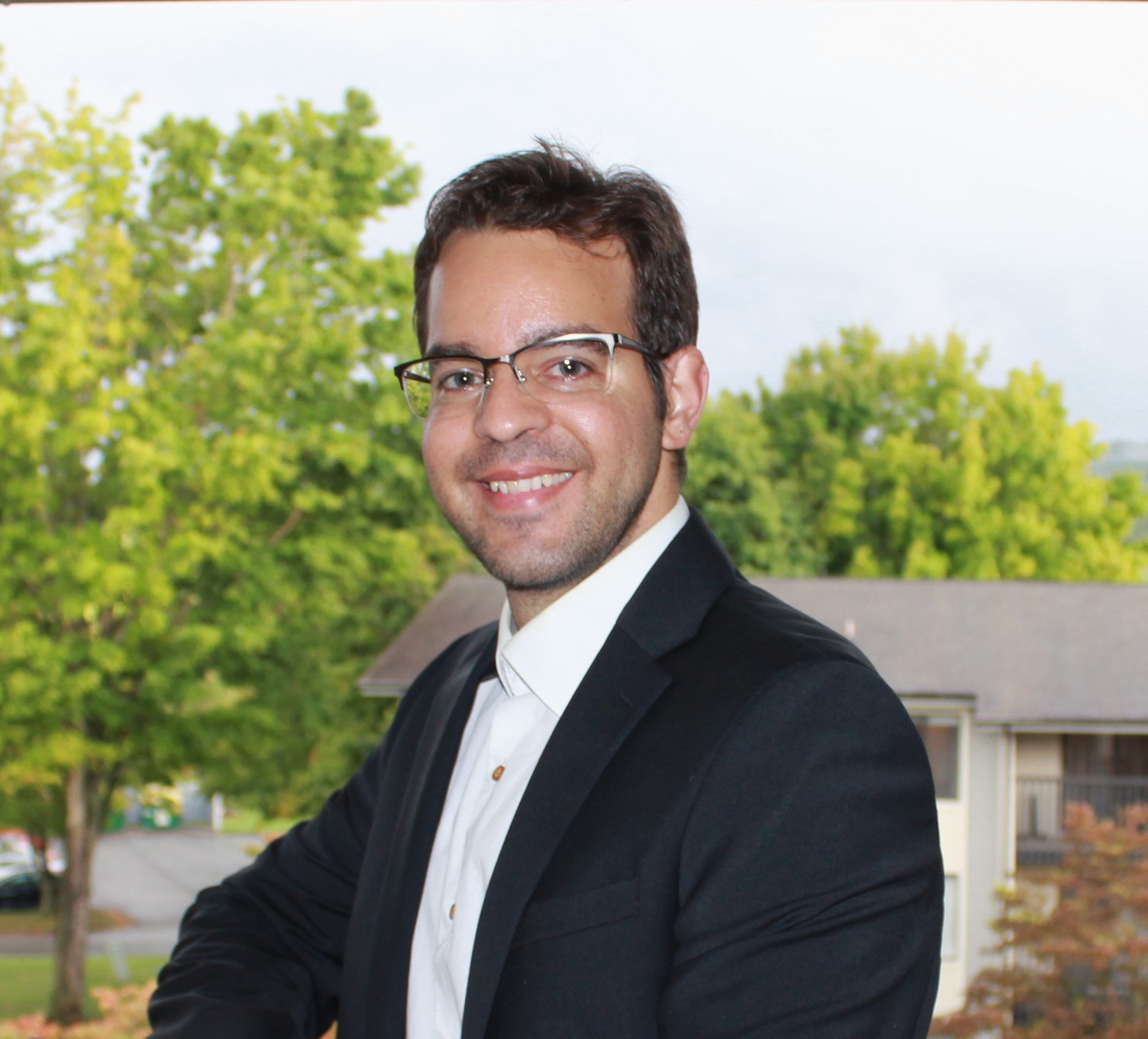}}]{German Farinas Perez}
(Graduate Student Member, IEEE) received the B.Sc. degree in electrical engineering from the Instituto Superior Polit\'ecnico Jos\'e Antonio Echeverr\'ia (CUJAE), Havana, Cuba, in 2010, and the M.Sc. degree in space geophysics from the National Institute for Space Research (INPE), S\~ao Jos\'e dos Campos, Brazil, in 2015. He is currently pursuing the Ph.D. degree in electrical engineering with the Bradley Department of Electrical and Computer Engineering at Virginia Tech, Blacksburg, VA, USA.

From 2010 to 2013, he was a Junior Researcher at the Institute of Geophysics and Astronomy, Havana, Cuba, and from 2017 to 2018, he was a Research Assistant with the NASA Goddard Space Flight Center through the Catholic University of America, Greenbelt, MD, USA. He completed summer research internships with the Advanced Concepts Laboratory at the Georgia Tech Research Institute (GTRI), Atlanta, GA, USA, in 2025, and with the U.S. Air Force Research Laboratory (AFRL), Fairborn, OH, USA, in 2026. His current research interests include computational electromagnetics, surface integral equation formulations, generalized sheet transition conditions (GSTCs), metasurface synthesis, and GPU-accelerated numerical methods for electromagnetic scattering.
\end{IEEEbiography}

\begin{IEEEbiography}[{\includegraphics[
  width=1in,height=1.25in,
  trim=329.376bp 0bp 329.376bp 0bp,clip,keepaspectratio
]{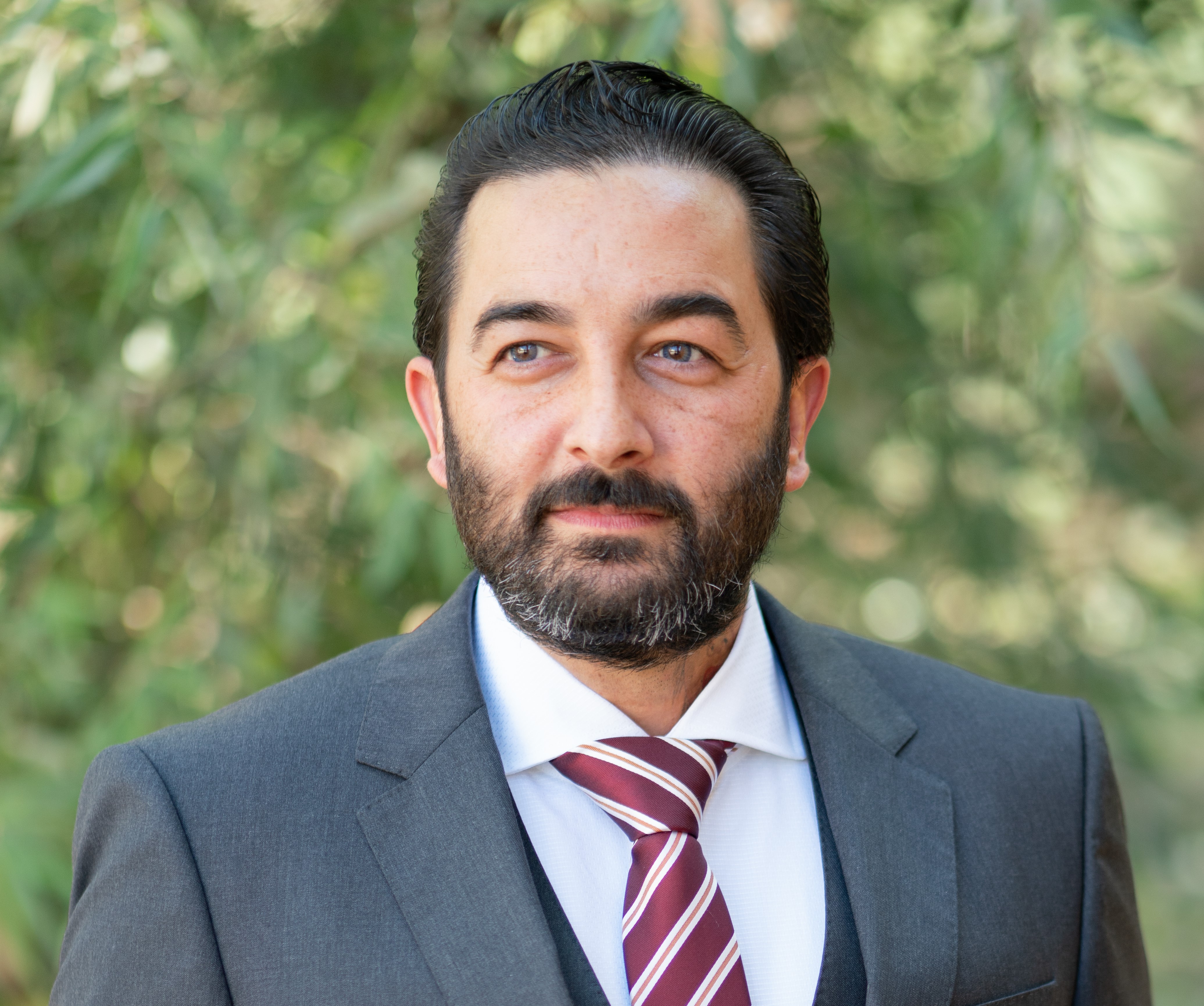}}]{Jordan Budhu}
(Senior Member, IEEE) received the M.S. degree in electrical engineering from California State University, Northridge, CA, USA, in 2010, and the Ph.D. degree in electrical engineering from the University of California, Los Angeles, CA, USA, in 2018. He was hired as an Assistant Professor with Virginia Tech, Blacksburg, VA, USA, in 2022, where he is currently the Steven O. Lane Junior Faculty Fellow of electrical and computer engineering with the Bradley Department of Electrical and Computer Engineering. He was a Postdoctoral Research Fellow in the Radiation Laboratory and a Lecturer in the Department of Electrical Engineering and Computer Science at the University of Michigan, Ann Arbor, MI, USA, from 2019 to 2022. In 2011 and 2012, he was a Graduate Student Intern at the NASA Jet Propulsion Laboratory. In 2017, he was named a Teaching Fellow at the University of California, Los Angeles. In 2025 he was a AFOSR Summer Faculty Fellow with the Computational Methods for Antenna Designs Group at Wright Patterson Air Force Base.

His research interests are in metamaterials and metasurfaces, computational electromagnetics algorithms for metamaterial and metasurface design, conformal beamforming antennas, nanophotonics and metamaterials for the infrared, 3-D printed inhomogeneous lens design, CubeSat antennas, reflectarray antennas, and antenna theory. Dr. Budhu’s awards and honors include the 2010 Eugene Cota Robles Fellowship from UCLA, the 2012 Best Poster award at the IEEE Coastal Los Angeles Class-Tech Annual Meeting, the 2018 UCLA Henry Samueli School of Engineering and Applied Science Excellence in Teaching Award, the first-place award for the 2019 USNC-URSI Ernst K. Smith Student Paper Competition at the 2019 Boulder National Radio Science Meeting, 2025 Best Paper at the IEEE AP-S/URSI Annual Meeting Industry Paper Competition, 2026 Best Antenna Theory and Design Paper Award at the European Conference on Antennas and Propagation, 2022 AP-S Student Paper Contest, Second Place (as co-author of student author), 2019, 2022, 2025 Nominee for R.W.P. King Best Transactions Paper Award, and the Steven O. Lane Junior Faculty Fellowship of Electrical and Computer Engineering in the Bradley Department of Electrical and Computer Engineering, Virginia Tech.
\end{IEEEbiography}

\end{document}